\pdfoutput=1

\documentclass[unnumsec,webpdf,contemporary,large]{oup-authoring-template}%
\DeclareFontShape{OT1}{cmss}{b}{n}{<->ssub*cmss/bx/n}{}

\graphicspath{{Fig/}}
\usepackage{booktabs}
\newcommand{\societylogo}{}

\usepackage{etoolbox}
\usepackage{array}
\usepackage{listings}

\makeatletter

\def\ps@headings{%
  \let\@oddfoot\@empty\let\@evenfoot\@empty
  \def\@evenhead{\hbox to \textwidth{\sffamily\fontseries{m}\fontsize{9bp}{10bp}\selectfont\thepage\hfill}}%
  \def\@oddhead{\hbox to \textwidth{\hfill\sffamily\fontseries{m}\fontsize{9bp}{10bp}\selectfont\thepage}}%
  \def\titlemark##1{\markboth{##1}{##1}}}
\def\ps@opening{%
  \let\@oddhead\@empty\let\@evenhead\@empty
  \let\@oddfoot\@empty\let\@evenfoot\@empty}
\patchcmd{\@maketitle}{\null\vspace*{40bp}\nointerlineskip}{\null\vspace*{-30bp}\nointerlineskip}{}%
  {\PackageWarning{main}{title spacing patch failed; oup-authoring-template.cls changed}}

\makeatother

\begin{document}

\firstpage{1}

\title[pricu]{pricu: a Python interface\\to harmonized intensive care data}

\author[1,$\ast$]{Manuel Burger\ORCID{0000-0002-2050-8309}}
\author[1,2,3,4,$\ast$]{Gunnar R\"atsch\ORCID{0000-0001-5486-8532}}

\address[1]{\orgdiv{Department of Computer Science}, \orgname{ETH Zurich}, \orgaddress{\country{Switzerland}}}
\address[2]{\orgdiv{AI Center}, \orgname{ETH Zurich}, \orgaddress{\country{Switzerland}}}
\address[3]{\orgname{Swiss Institute of Bioinformatics}, \orgaddress{Zurich, \country{Switzerland}}}
\address[4]{\orgdiv{Medical Informatics Unit}, \orgname{University Hospital Zurich}, \orgaddress{\country{Switzerland}}}

\corresp[$\ast$]{Corresponding authors. \href{mailto:Manuel.Burger@inf.ethz.ch}{Manuel.Burger@inf.ethz.ch}; \href{mailto:Gunnar.Raetsch@inf.ethz.ch}{Gunnar.Raetsch@inf.ethz.ch}}

\abstract{
\textbf{Summary:} \texttt{pricu} is an independent Python implementation of the concept engine of the R package \texttt{ricu} on the Polars data frame library.
It ports the concept definitions of \texttt{ricu} and extends them from 121 to 208 harmonized clinical concepts for six intensive care unit databases and three openly available demo datasets, with data import, cohort filtering, per-stay time series and event export.
We validated \texttt{pricu} against \texttt{ricu} 0.6.3 on the same raw data.
The validation revealed defects in \texttt{ricu}, which we corrected in the reference.
Against the corrected reference, 1,878 of 1,882 pairs of concept and data source met the predefined agreement criteria, with the remaining differences explained.
With eight threads, \texttt{pricu} ran 1.9 to 20 times faster.
\\
\textbf{Availability and implementation:} \texttt{pricu} is written in Python (version 3.11 or later) and released under the GNU General Public License, version 3.
Source code: \url{https://github.com/ratschlab/pricu}; archived release: \url{https://doi.org/10.5281/zenodo.24970393}; installation: \mbox{\texttt{pip install pricu}}; documentation: \url{https://pricu.readthedocs.io}.\\
\textbf{Contact:} \href{mailto:Manuel.Burger@inf.ethz.ch}{Manuel.Burger@inf.ethz.ch}; \href{mailto:Gunnar.Raetsch@inf.ethz.ch}{Gunnar.Raetsch@inf.ethz.ch}\endgraf}%

\maketitle

\section{Introduction}

Machine learning research on intensive care unit (ICU) data \cite{hyland2020early,huser2025rms,Burger2025.07.25.25331635,yeche2024dynamicsurvivalanalysisearly,pmlr-v225-kuznetsova23a-step-embedding} relies on a few large public databases: MIMIC-III and MIMIC-IV \cite{johnson2016mimic,johnson2023mimic}, the eICU Collaborative Research Database (eICU) \cite{pollard2018eicu}, HiRID \cite{hyland2020early,hirid}, AmsterdamUMCdb (AUMCdb) \cite{amsterdam-umcdb,DANS-amsterdamumcdb-rembrandt} and SICdb \cite{rodemund2023sicdb,PhysioNet-sicdb-1.0.6}.
Databases differ in the tables, identifiers, units and time representation they use for the same clinical observations.
Terminologies such as LOINC \cite{mcdonald2003loinc} and common data models such as OMOP \cite{hripcsak2015ohdsi} standardize record naming and storage.
Data in such a model still need code sets and unit conversion for every research variable before analysis \cite{bradwell2022harmonizing}.
A study across several databases must therefore find the source records of each variable, convert their values and align their times for each database.

The R package \texttt{ricu} \cite{bennett2023ricu} addresses this problem declaratively with a shared concept dictionary.
Data-source configurations describe each database's tables.
For each concept, such as heart rate or serum lactate, the dictionary specifies the table and rows in each database and the conversion to a common unit.
One call then returns the concept in the same format from every database that provides it.
The cohorts of Yet Another ICU Benchmark (YAIB) \cite{van2023yet}, studies of model transfer between hospitals \cite{moor2023predicting,rockenschaub2024impact,10.1093/rssdat/udag001} and harmonized training sets for foundation models \cite{burger2024foundationmodelscriticalcare,Burger2025.07.25.25331635} all use \texttt{ricu}.

\texttt{ricu} is written in R, but most of this downstream work uses Python.
ICU data pose many open machine learning problems, such as robustness and distribution shift between hospitals.
Yet researchers without clinical expertise often turn to other domains when accessing and preparing the data is a large barrier.
Using \texttt{ricu} from Python requires maintaining a separate R environment and transferring extracted data between languages.

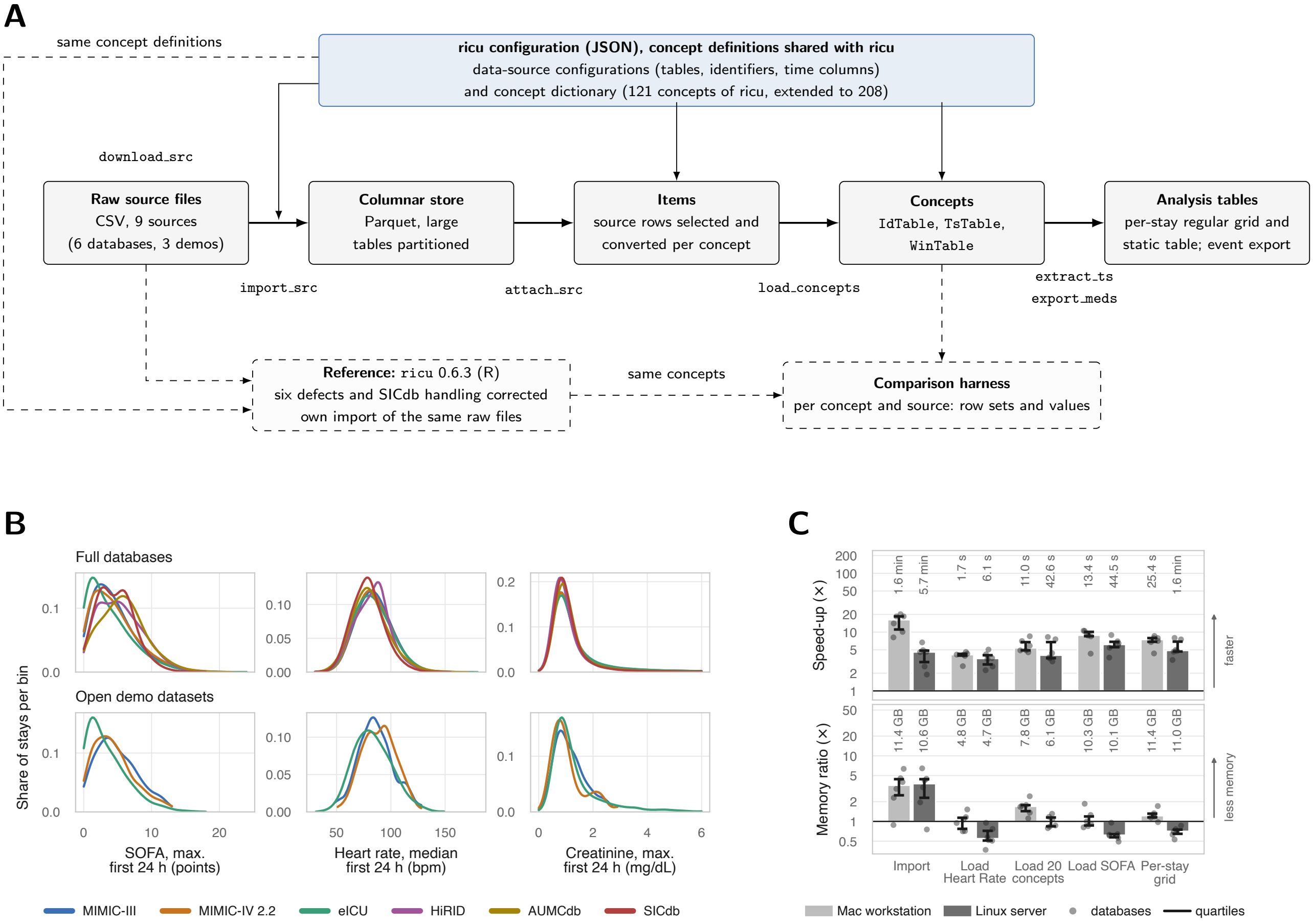
\begin{figure*}[!t]
\centering
\definecolor{figblue}{HTML}{3B6FB6}
\newcommand{\panelletter}[1]{{\fontsize{12bp}{14bp}\selectfont\bfseries #1}}
\noindent\makebox[\textwidth][l]{\panelletter{A}}\par
\resizebox{\textwidth}{!}{%
\begin{tikzpicture}[
    >=latex,
    font=\footnotesize,
    stage/.style={draw, rounded corners=2pt, align=center, text width=2.9cm, minimum height=1.25cm, fill=black!4},
    cfg/.style={draw=figblue, rounded corners=2pt, align=center, text width=10.6cm, minimum height=0.95cm, fill=figblue!12},
    refbox/.style={draw, dashed, rounded corners=2pt, align=center, text width=4.6cm, minimum height=1.0cm, fill=black!1},
    lab/.style={font=\scriptsize\ttfamily, align=center},
    note/.style={font=\scriptsize, align=center}]
  \node[cfg] (cfg) at (8.0,2.3) {\textbf{ricu configuration (JSON), concept definitions shared with ricu}\\
     data-source configurations (tables, identifiers, time columns) and concept dictionary (121 concepts of ricu, extended to 208)};
  \node[stage] (raw)  at (0,0)    {\textbf{Raw source files}\\ CSV, 9 sources\\ (6 databases, 3 demos)};
  \node[stage] (pq)   at (4.0,0)  {\textbf{Columnar store}\\ Parquet, large tables partitioned};
  \node[stage] (itm)  at (8.0,0)  {\textbf{Items}\\ source rows selected and converted per concept};
  \node[stage] (cnc)  at (12.0,0) {\textbf{Concepts}\\ \texttt{IdTable}, \texttt{TsTable}, \texttt{WinTable}};
  \node[stage] (out)  at (16.0,0) {\textbf{Analysis tables}\\ per-stay regular grid and static table; event export};
  \draw[->, thick] (raw) -- (pq);
  \draw[->, thick] (pq)  -- (itm);
  \draw[->, thick] (itm) -- (cnc);
  \draw[->, thick] (cnc) -- (out);
  \node[lab] at (2.0,-1.0)  {import\_src};
  \node[lab] at (6.0,-1.0)  {attach\_src};
  \node[lab] at (10.0,-1.0) {load\_concepts};
  \node[lab] at (14.0,-1.0) {extract\_ts\\ export\_meds};
  \node[lab] at (0,1.0) {download\_src};
  \draw[->] ([yshift=-0.2cm]cfg.west) -| (2.0,0.04);
  \draw[->] (8.0,1.82) -- (8.0,0.63);
  \draw[->] (12.0,1.82) -- (12.0,0.63);
  \node[refbox] (ref) at (4.0,-2.6) {\textbf{Reference:} \texttt{ricu} 0.6.3 (R)\\ six defects and SICdb handling corrected\\ own import of the same raw files};
  \node[refbox] (cmp) at (12.0,-2.6) {\textbf{Comparison harness}\\ per concept and source: row sets and values};
  \draw[->, dashed] (0,-0.63) |- ([yshift=0.22cm]ref.west);
  \draw[->, dashed] ([yshift=0.2cm]cfg.west) -- (-2.15,2.5) |- ([yshift=-0.22cm]ref.west);
  \node[note] at (-0.1,2.72) {same concept definitions};
  \draw[->, dashed] (ref) -- (cmp);
  \draw[->, dashed] (cnc.south) -- (cmp.north);
  \node[note] at (8.0,-2.3) {same concepts};
\end{tikzpicture}%
}

\vspace{10mm}
\newcommand{\figpanel}[3]{%
  \IfFileExists{Fig/#1}{\includegraphics[width=#2]{#1}}%
  {\fbox{\parbox[c][3.2cm][c]{#2}{\centering\footnotesize #3}}}}
\newsavebox{\figBbox}
\begin{minipage}[t]{0.58\textwidth}
\panelletter{B}\par
\global\sbox{\figBbox}{\figpanel{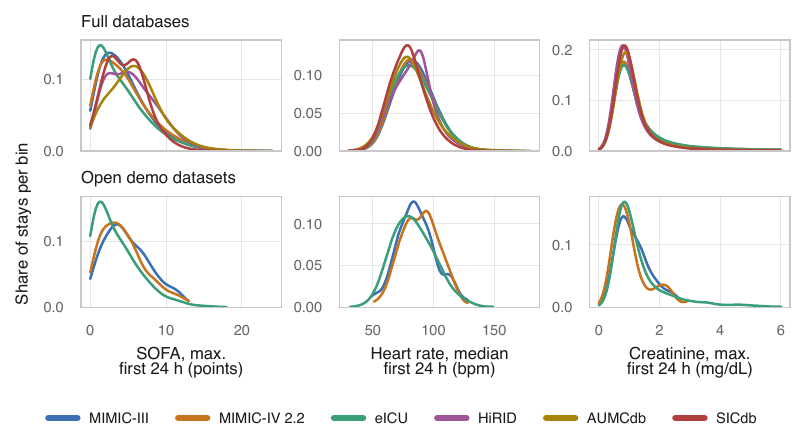}{0.95\textwidth}{panel B: Fig/distributions\_figure1.pdf from pricu-paper out/}}%
\usebox{\figBbox}
\end{minipage}\hfill
\begin{minipage}[t]{0.40\textwidth}
\panelletter{C}\par
\IfFileExists{Fig/benchmark.pdf}{\includegraphics[height=\ht\figBbox]{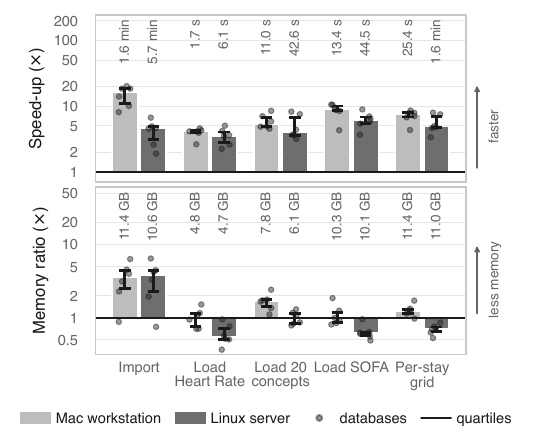}}%
{\figpanel{benchmark.pdf}{0.95\textwidth}{panel C: Fig/benchmark.pdf = pricu-paper out/bench\_compact\_column.pdf}}
\end{minipage}
\caption{\textbf{Data flow, harmonized output and cost of \texttt{pricu}}.
\textbf{(A)} Each source's raw files are imported once into Parquet.
The configuration of \texttt{ricu} specifies which source rows become items and how.
The engine combines items into clinical concept tables with identifier, time and interval metadata.
The engine can place concepts on a regular grid within each stay or export them as events.
Dashed elements show the validation against the corrected R package \texttt{ricu} 0.6.3.
Both engines share concept definitions and independently import the same raw files.
\textbf{(B)} Distributions of one value per adult ICU stay from the first 24 hours after admission: maximum SOFA score, median heart rate and maximum serum creatinine, converted to mg/dL in every database.
The top row shows the six full databases.
The bottom row shows the three demo datasets in the colors of their parent databases.
Each curve is a kernel density estimate with a fixed bandwidth.
Supplementary Figure~\ref{fig:dist-source} shows one panel per database.
\textbf{(C)} Speed-up (top) and memory ratio (bottom) comparing \texttt{pricu} with \texttt{ricu} at five stages.
The SICdb import ran with corrected \texttt{ricu}, as the stock release cannot import it.
Bars give the median ratio \texttt{ricu}/\texttt{pricu} over the six databases, light on the Mac workstation and dark on the Linux server.
Labels show the median wall time and peak memory of \texttt{pricu} across the six databases.
}
\label{fig:overview}

\end{figure*}

We describe \texttt{pricu}, a Python implementation of the concept engine of \texttt{ricu} using the Polars data frame library \cite{polars}.
It executes the concept definitions of \texttt{ricu} with its own code.
Sharing the definitions keeps concepts interchangeable between the two languages.
We tested the implementation by comparing both engines value by value for each concept.
Any disagreement requires explanation and may reveal a defect in either engine.
We used six full databases and three demo datasets (Fig.~\ref{fig:overview}A).
Beyond \texttt{ricu}, \texttt{pricu} adds steps that follow concept loading in most machine learning projects: cohort filtering, extraction of regularly sampled time series per ICU stay, and concept export as an event stream, with a Medical Event Data Standard (MEDS) adapter \cite{mcdermott2025meds}.

\section{Implementation}

\subsection{Configuration and data sources}
\texttt{pricu} ships the concept dictionary of \texttt{ricu} 0.6.3 and data-source configurations for nine sources: MIMIC-III 1.4 \cite{MIMIC-III}, MIMIC-IV 2.2 \cite{PhysioNet-mimiciv-2.2} and 3.1 \cite{PhysioNet-mimiciv-3.1}, eICU 2.0 \cite{PhysioNet-eicu-crd-2.0}, HiRID 1.1.1 \cite{hirid}, AUMCdb 1.0.2 \cite{amsterdam-umcdb,DANS-amsterdamumcdb-rembrandt} and SICdb 1.0.6 \cite{rodemund2023sicdb,PhysioNet-sicdb-1.0.6}, and the openly available demo subsets of MIMIC-III 1.4 \cite{PhysioNet-mimiciii-demo-1.4}, MIMIC-IV 2.2 \cite{PhysioNet-mimic-iv-demo-2.2} and eICU 2.0.1 \cite{PhysioNet-eicu-crd-demo-2.0.1}.
Together, the six full databases hold more than 370,000 ICU stays and more than three billion imported rows.
Small data-source configuration changes make every table importable.
\texttt{pricu} keeps the 121 concept definitions of \texttt{ricu} and corrects one unit conversion (Supplementary Section~\ref{sec:origin}).
\texttt{pricu} adds 87 concepts from the harmonization work of the ICU foundation model ICareFM \cite{Burger2025.07.25.25331635}, among them further laboratory values, hemodynamic and ventilator variables, drug rates and treatment indicators.
Two physicians checked item assignments for the treatment concepts in that work \cite{Burger2025.07.25.25331635}.
A few added concepts, such as ICU and hospital mortality, follow the extensions of \texttt{ricu} in YAIB \cite{van2023yet}.
The dictionary of \texttt{pricu} 0.1.0 holds 208 concepts in 15 categories.
Of the 121 concepts of \texttt{ricu}, 119 link to a standard concept of the OMOP vocabulary \cite{hripcsak2015ohdsi} (Supplementary Section~\ref{sec:ext}).

\subsection{Download and import}
\texttt{download\_src} fetches the raw files of a source from PhysioNet \cite{goldberger2000physiobank} and verifies them against published checksums.
\texttt{import\_src} converts raw text files to Parquet once.
Large tables are partitioned and read as a stream to reduce runtime memory.
\texttt{attach\_src} then opens a source for querying (example in Supplementary Section~\ref{sec:session}).

\subsection{Tables and concept loading}
Results use three table classes matching those of \texttt{ricu}: \texttt{IdTable} for values per patient or stay, \texttt{TsTable} for time series with a fixed time step, and \texttt{WinTable} for intervals such as infusions.
Each class wraps a Polars data frame and records which columns hold identifiers, time and duration.
Polars operations on the table preserve this information.

\texttt{load\_concepts} selects the configured source rows of each requested concept, converts values and units, sets all times relative to the start of the stay and aggregates to the requested time grid.
Concepts such as the Sequential Organ Failure Assessment (SOFA) score \cite{vincent1996sofa} and the Sepsis-3 criterion \cite{sepsis-3-consensus} are calculated from other concepts.
Transformation functions referenced in the configurations were ported from R.

\subsection{Per-stay time series and export}
\texttt{extract\_ts} loads concepts onto a regular grid within each stay at a chosen step.
It includes static variables such as age and sex.
The same request returns harmonized values from every database (Fig.~\ref{fig:overview}B).
\texttt{apply\_exclusions} filters cohorts sequentially and reports how many stays each criterion removes.
With \texttt{merge=False}, \texttt{load\_concepts} instead returns one long table per concept, an event stream that \texttt{export\_meds} converts to MEDS.

\subsection{Requirements}
\texttt{pricu} requires Python 3.11 or later and four packages (\texttt{polars} 2.0 or later, \texttt{pyarrow}, \texttt{pydantic}, \texttt{certifi}).
It contains no compiled code of its own and needs no R installation.
It runs on Linux and macOS.

\section{Validation}

\subsection{Design}
We validated \texttt{pricu} against \texttt{ricu} 0.6.3 from CRAN.
Both tools independently imported the same raw files.
Agreement therefore covers the whole path from raw files to concept tables.
We ran up to two tests per concept and source.
The concept test loads each concept on its own at a one-hour time step and compares complete tables.
For time-dependent concepts, the per-stay test compares each stay's \texttt{extract\_ts} grid with \texttt{ricu}.
We judge row sets and values separately.
A numerical value agrees if its absolute or relative difference is at most $10^{-4}$.
A concept test passes if at most 0.2\% of the values disagree and the numbers of rows differ by at most 1\%.
The limits are the same for every concept and source (Supplementary Section~\ref{sec:protocol}).

\texttt{ricu} 0.6.3 lacks the 87 added concepts.
The comparison code adds ICareFM's R definitions in memory.
They require three small extensions to \texttt{ricu} functions (Supplementary Section~\ref{sec:patches}).
We apply the same tests and report the added concepts separately (Supplementary Section~\ref{sec:results-added}).

\subsection{Defects in ricu}
Six disagreements were traced to defects in \texttt{ricu} 0.6.3, in infusion segments, time origins, interval merging, time grids and a vasopressor indicator.
The comparison code corrects them in memory when it generates the reference, and \texttt{pricu} implements the intended behavior.
Three have previously been reported publicly (Supplementary Section~\ref{sec:patches}) and remain open.
SICdb needed further corrections, including its import, time handling and infusion durations.
\texttt{pricu} handles these cases correctly, and the reference was corrected in the same way (Supplementary Section~\ref{sec:sic}).

\subsection{Agreement}
Pairs count MIMIC-IV 2.2 and 3.1 separately.
We excluded pairs with no mapping in the source or no data extracted from either tool (Supplementary Section~\ref{sec:results}).
\textbf{Rows.} In the concept test, both tools returned identical rows in 1,105 of 1,109 pairs of \texttt{ricu} concepts and in 756 of 773 pairs of added concepts.
The SOFA scores failed in eICU and AUMCdb because of \texttt{pricu}'s default limit for very long stays.
They passed when restricted to the ICU stays (Supplementary Section~\ref{sec:results}).
\textbf{Values.} The values agreed in all 1,878 pairs whose rows met the criteria.
In six of them, a small share lay beyond the tolerance.
They reflect floating-point rounding at a score threshold and rounding of negative times (Supplementary Section~\ref{sec:diff}).
\textbf{Per-stay grids.} No comparison failed in any source.

\subsection{Performance}
We measured wall time and peak memory of both tools on the same raw files, on a Mac workstation and a Linux server.
We repeated each stage three times in fresh eight-thread processes.
For loading and grids the reference was the corrected \texttt{ricu} (Fig.~\ref{fig:overview}C, Supplementary Section~\ref{sec:bench}) and \texttt{pricu}'s default limits for very long stays were turned off.
\texttt{pricu} imported the raw files 8 to 20 times faster on the Mac workstation and 1.9 to 6.7 times on the Linux server.
SOFA loading and per-stay grid extraction ran 4 to 11 times faster on the Mac workstation and 3 to 9 times on the Linux server.
Peak memory ranged from about 3.8 times less than \texttt{ricu} for the import to 1.8 times more for loading heart rate on the Linux server (medians).
Four worker threads made loading 20 concepts and grid extraction a further 1.8 times faster at 1.4 times the memory (medians).

\subsection{Tests and reproducibility}
Over 3,000 tests and the comparison harness cover 98\% of the codebase.
The comparison code is part of the repository and runs in continuous integration on three open demo datasets.
A separate repository (\url{https://github.com/ratschlab/pricu-paper}) produces the benchmark, figures and tables and runs the comparison with one command.

\section{Discussion and conclusion}

\texttt{pricu} is an independent Python engine for the clinical concepts of \texttt{ricu} and its extension.
Against the corrected reference, 1,878 of 1,882 pairs of concept and source matched overall and the remaining four match when restricted to the ICU stays.
With eight threads, every measured stage ran 1.9 to 20 times faster in \texttt{pricu}.
The dictionary covers labels for common prediction tasks, including in-hospital mortality, length of stay and the Sepsis-3 criterion \cite{sepsis-3-consensus,moor2023predicting}.
We see \texttt{pricu} as a place for the community to collect and align definitions of harmonized inputs and labels.
The \texttt{pricu} concept engine complements other harmonization approaches.
Curated code for a single database, such as the MIMIC Code Repository \cite{johnson2018mimiccode}, does not transfer to other databases.
BlendedICU \cite{olliver2023blendedicu} converts a fixed set of ICU databases to the OMOP common data model and produces a new copy of the data rather than concepts on demand.
The MEDS standard fixes the format of event data but defines no clinical concepts.
PyHealth provides dataset loaders and modeling pipelines for MIMIC-III, MIMIC-IV and eICU \cite{yang2023pyhealth,wu2026pyhealth20comprehensiveopensource}.
Version 2.2.0 (December 2026) adds a loader for HiRID and the five prediction tasks of YAIB \cite{van2023yet}.
The task code defines their items separately for each database.
PyHealth has no general concept layer for ICU measurements and scores.
WeavEHR \cite{brauckmann2026weavehr} brings the concept approach of \texttt{ricu} to Python and writes the concepts as MEDS events.
It takes many item mappings from \texttt{ricu} and compares the inputs of only one database with \texttt{ricu}.
It implements SOFA and Sepsis-3 with the thresholds of \texttt{ricu} but its own timing, and reports no comparison of these scores.
\texttt{pricu} instead keeps the dictionary of \texttt{ricu} and was validated against \texttt{ricu} value by value.
Apart from rare rounding and tie-breaking differences, its values differ only where we corrected defects.
Work built on \texttt{ricu}, such as YAIB \cite{van2023yet} and ICareFM \cite{Burger2025.07.25.25331635}, can therefore move to Python on a validated basis.
\texttt{pricu} and WeavEHR share a Polars engine, streamed import and MEDS export.

For event-based models, \texttt{pricu} loads concepts as event streams at a chosen time step and optionally without aggregation.
The MEDS export writes these harmonized streams directly.
However, many classical machine learning models still take regular per-stay grids as input, in clinical studies and in methodological research on real data.
Robust grid extraction therefore remains a core function of \texttt{pricu}.

Several limitations apply.
Additional clinical validation of the concept definitions was not our aim.
We rely on the established use of \texttt{ricu} in the studies cited above and on ICareFM, which used these concepts at scale with external validation \cite{Burger2025.07.25.25331635}.
We kept known issues in the inherited item mappings for comparability (Supplementary Section~\ref{sec:diff}).
Future releases will fix them.
Seven of the 13 public databases that ICareFM harmonizes are not yet part of \texttt{pricu}: NWICU \cite{nwicu-dataset}, PICdb \cite{PhysioNet-picdb-1.1.0}, Zigong \cite{zigong-ehr-dataset}, MIMIC-IV-ED \cite{johnson_mimic-iv-ed_2023}, MC-MED \cite{kansal2025mcmed}, INSPIRE \cite{lim2024inspire} and EHRSHOT \cite{wornow2023ehrshot}.
A development version already includes them and compares them with ICareFM's R implementation.
A future release will add their estimated 320,000 stays with the concept set of \texttt{pricu} 0.1.0.
Cohort exclusion, parallel loading and MEDS export have no counterpart in \texttt{ricu}.
We test them separately (Supplementary Section~\ref{sec:ext}).

Beyond the ICareFM databases, we plan to extend \texttt{pricu} to new databases as they are released and to settings outside the ICU, such as emergency departments and surgery.
We also plan higher-resolution multivariate time series, such as electrocardiography, photoplethysmography and respiratory waveforms.
Treatments, notoriously labor-intensive to harmonize, will remain a focus.
The Biomedical Informatics group at ETH Zurich maintains \texttt{pricu} in a public repository with an issue tracker, contribution guidelines and citation metadata.
The repository, archived release and package index entry will remain available for at least two years after publication.

\section{Acknowledgments}
We thank the authors of the R package \texttt{ricu}, Nicolas Bennett, Drago Ple\v{c}ko and Ida-Fong Ukor, whose design and configuration files \texttt{pricu} builds on.

\section{Funding}
This work was supported by the Strategic Focus Area ``Personalized Health and Related Technologies (PHRT)'' of the ETH Domain (Swiss Federal Institutes of Technology) [grant number 2022-278]; an Apple Scholars in AIML PhD fellowship [to M.B.]; and ETH Zurich core funding [to G.R.].

\section{Conflicts of interest}
G.R.\ is a cofounder of Computomics GmbH, Germany, and one of its shareholders. M.B.\ declares no competing interests.

\section{Data availability}
No new patient data were collected for this article.
\texttt{pricu} contains no patient data.
The databases it reads are third-party data under restricted access: MIMIC-III, MIMIC-IV, eICU, HiRID and SICdb are available from PhysioNet to credentialed users who have signed the data use agreement of the respective project (HiRID and SICdb require an additional approval), and AUMCdb is available from its provider on request.
The demo datasets of MIMIC-III, MIMIC-IV and eICU are openly available from PhysioNet.
The dataset versions used are listed with their citations in Supplementary Table~\ref{tab:sources}.
This article reports only aggregate results.
These include counts of concepts, rows and values from the comparison, timing and memory measurements from the benchmark, and distributions of one value per stay.
These results and the code that produces them are in the public repository of this article (\url{https://github.com/ratschlab/pricu-paper}).
The source code of \texttt{pricu} is at \url{https://github.com/ratschlab/pricu}.
Both repositories are archived on Zenodo (\url{https://doi.org/10.5281/zenodo.24970393} and \url{https://doi.org/10.5281/zenodo.25641672}).

\section{Use of artificial intelligence tools}
Large language models (Claude Opus 5.5 and Fable 5.2, Anthropic; GPT-6.2 Sol and GPT-6.2 Astra, OpenAI) were used to help phrase or rephrase parts of the manuscript and the Supplementary Material; the authors reviewed and edited all text.
Large parts of the source code of \texttt{pricu}, of its tests and of the comparison harness were written with coding agents (Claude Code and Codex) based on the same models.
The authors take full responsibility for the software and for the content of this article.

\bibliographystyle{oup-plain}

\setcounter{section}{0}\setcounter{table}{0}\setcounter{figure}{0}
\setcounter{secnumdepth}{2}
\makeatletter\@unnumsecfalse\makeatother
\renewcommand{\thesection}{S\arabic{section}}
\renewcommand{\thetable}{S\arabic{table}}
\renewcommand{\thefigure}{S\arabic{figure}}
\def\theHsection{S\arabic{section}}
\def\theHtable{S\arabic{table}}
\def\theHfigure{S\arabic{figure}}
\twocolumn[{\section*{\texorpdfstring{\LARGE Supplementary material}{Supplementary material}}
  {\centering
  {\large\bfseries pricu: a Python interface to harmonized intensive care data\par}
  \vspace{4pt}
  {\normalsize Manuel Burger and Gunnar R\"atsch\par}}
  \vspace{12pt}}]
\newsavebox{\suppfitbox}
\AddToHook{env/tabular/before}{\begin{lrbox}{\suppfitbox}}
\AddToHook{env/tabular/after}{\end{lrbox}%
  \ifdim\wd\suppfitbox>\linewidth\resizebox{\linewidth}{!}{\usebox{\suppfitbox}}\else\usebox{\suppfitbox}\fi}

\noindent Abbreviations of the data sources follow the main text.
Table~\ref{tab:sources} lists the names that \texttt{pricu} uses for each database and demo subset, written in \texttt{typewriter}.

\section{Supported sources and concepts}

\subsection{Sources}
Table~\ref{tab:sources} lists the nine sources of \texttt{pricu} 0.1.0 and their versions.
For MIMIC-IV, \texttt{pricu} supports versions 2.2 and 3.1 and by default reads the latest one present.

\begin{table*}[!t]
\centering
\caption{Data sources supported by \texttt{pricu} 0.1.0. ``Tables'' is the number of tables
declared in the data-source configuration. For SICdb, it includes the per-minute table, which is imported only on request. eICU: eICU Collaborative Research Database. AUMCdb: AmsterdamUMCdb.}
\label{tab:sources}
\begin{tabular}{lllrl}
\hline
Source & Database & Version & Tables & Access \\
\hline
\texttt{mimic}       & MIMIC-III \cite{johnson2016mimic,MIMIC-III} & 1.4   & 26 & PhysioNet, credentialed \\
\texttt{mimic\_demo} & MIMIC-III demo \cite{PhysioNet-mimiciii-demo-1.4}       & 1.4   & 25 & PhysioNet, open \\
\texttt{miiv}        & MIMIC-IV \cite{johnson2023mimic,PhysioNet-mimiciv-2.2,PhysioNet-mimiciv-3.1} & 2.2, 3.1 & 31 & PhysioNet, credentialed \\
\texttt{miiv\_demo}  & MIMIC-IV demo \cite{PhysioNet-mimic-iv-demo-2.2}        & 2.2   & 31 & PhysioNet, open \\
\texttt{eicu}        & eICU \cite{pollard2018eicu,PhysioNet-eicu-crd-2.0}          & 2.0   & 31 & PhysioNet, credentialed \\
\texttt{eicu\_demo}  & eICU demo \cite{PhysioNet-eicu-crd-demo-2.0.1}        & 2.0.1 & 31 & PhysioNet, open \\
\texttt{hirid}       & HiRID \cite{hyland2020early,hirid} & 1.1.1 & 5 & PhysioNet, credentialed and approved \\
\texttt{aumc}        & AUMCdb \cite{amsterdam-umcdb,DANS-amsterdamumcdb-rembrandt}    & 1.0.2 & 7 & provider, on request \\
\texttt{sic}         & SICdb \cite{rodemund2023sicdb,PhysioNet-sicdb-1.0.6}        & 1.0.6 & 9 & PhysioNet, credentialed and approved \\
\hline
\end{tabular}
\end{table*}

\subsection{Origin of the configuration}\label{sec:origin}
A concept is a clinical variable defined in a common way across databases.
\texttt{pricu} starts from the data-source configurations and the concept dictionary released with \texttt{ricu} 0.6.3 on CRAN.
It uses the configurations of the nine supported sources.
They differ from the CRAN files in the following points. Of these, only the magnesium conversion changes a concept definition of \texttt{ricu}:
\begin{itemize}
  \item \textbf{MIMIC-IV version 2.2.} \texttt{ricu} updated its MIMIC-IV configuration from version 1.0 to version 2.2 of the database.
        The configuration still lists eight columns that were removed in version 2.2.
        The admissions, laboratory item and input event tables each account for one of them, and the procedure event table for the other five.
        \texttt{pricu} removes these declarations. The same correction will be submitted to \texttt{ricu}.
  \item \textbf{MIMIC-IV version 3.1.} A version file adds the download address and the expected row counts of version 3.1.
        The table declarations and the concept items are shared with version 2.2.
  \item \textbf{Import settings.} Two fields that \texttt{ricu} does not have are added to table declarations: the text encoding of a table (Windows-1252 for the seven AUMCdb tables) and whether a table is imported as a stream.
  \item \textbf{AUMCdb height.} The admissions column \texttt{heightgroup}, which the dictionary refers to but the CRAN table declaration omits, is declared, together with \texttt{heightsource} from the same table.
  \item \textbf{MIMIC-IV demo.} \texttt{ricu} 0.6.3 has no MIMIC-IV demo source.
        \texttt{pricu} adds a data-source configuration for it, and every concept that is mapped for MIMIC-IV receives an identical mapping for the demo (89 concepts).
        \texttt{ricu} uses the same convention for its MIMIC-III and eICU demo sources.
  \item \textbf{OMOP links.} Each of the 121 concepts of \texttt{ricu} receives an additional \texttt{omop} entry (Section~\ref{sec:ext}).
        Concept loading does not read it.
  \item \textbf{Magnesium in eICU.} \texttt{ricu} converts values in mEq/L to mg/dL by dividing by 1.215.
        Magnesium is divalent, so 1 mEq/L is 1.215 mg/dL and the value must be multiplied.
        \texttt{pricu} multiplies (\texttt{ricu} issue \#81).
        The reference applies the same correction, so the comparison is not affected.
  \item \textbf{SICdb columns.} The SICdb configuration of \texttt{ricu} names columns as they are spelled in the files, but the import renames them, so no table can be loaded after import.
        \texttt{pricu} uses the renamed columns.
        One table declares a column under a name that version 1.0.6 does not use, and \texttt{pricu} uses the name of that version.
  \item \textbf{SICdb per-minute values.} SICdb stores its vital signs as hourly values and packs the per-minute values into one further column.
        \texttt{ricu} declares that column as a number, and its import fails (\texttt{ricu} issue \#64).
        The concepts use the hourly values, as in \texttt{ricu}, and the comparison runs on them.
        \texttt{pricu} can also import the per-minute values as a separate table with one row per minute.
        It unpacks them as the data provider's script does.
        To limit the import size, it imports this table only on request.
  \item \textbf{Added concepts.} 87 concepts from the harmonization work of ICareFM are added to the dictionary (Section~\ref{sec:concepts}).
        They do not change the 121 concepts of \texttt{ricu}.
\end{itemize}

\subsection{Concepts}\label{sec:concepts}
The dictionary of \texttt{ricu} 0.6.3 contains 121 concepts in 11 categories.
\texttt{pricu} 0.1.0 adds 87, for 208 concepts in 15 categories (Table~\ref{tab:categories}).
Of the 121 concepts of \texttt{ricu}, eight are static (one value per patient or stay), four are returned as intervals and 109 as time series.
Twenty-seven are derived concepts, computed from other concepts (recursive concepts in the software).
A derived concept is available in a source when its inputs are.
The number with a direct mapping is 91 for MIMIC-III, 89 for MIMIC-IV, 89 for eICU, 87 for AUMCdb, 76 for HiRID and 66 for SICdb.
Each demo source has the mappings of its parent.
The derived concepts include the SOFA score \cite{vincent1996sofa} and its components, the Sepsis-3 criterion and the quick SOFA score (qSOFA) \cite{sepsis-3-consensus}, the systemic inflammatory response syndrome (SIRS) criteria \cite{bone1992sirs}, the Modified Early Warning Score (MEWS) \cite{subbe2001mews} and the National Early Warning Score (NEWS) \cite{williams2022news}.

The 87 added concepts come from the harmonization work of ICareFM \cite{Burger2025.07.25.25331635}.
Most of them extend the support for laboratory values, hemodynamic monitoring, ventilator settings, drug rates and treatments, including indicators for drug classes and blood products.
Two physicians checked the item assignments of the treatment concepts in that work.
Five added concepts follow the extensions of \texttt{ricu} in the benchmark YAIB \cite{van2023yet}: ICU and hospital mortality, ethnicity, the hospital identifier and the urine rate.
Of the 87 added concepts, ten are static, one is returned as intervals and 76 as time series.
Eleven of them are derived from other concepts.
The number with a direct mapping is 72 for MIMIC-III, 71 for MIMIC-IV, 69 for eICU, 63 for AUMCdb, 60 for HiRID and 59 for SICdb.
Each demo source again has the mappings of its parent.

\begin{table}[!t]
\centering
\caption{Concepts per category in the concept dictionary of \texttt{pricu} 0.1.0: the concepts of \texttt{ricu} 0.6.3 and the added concepts.}
\label{tab:categories}
\begin{tabular}{lrrr}
\hline
Category & \texttt{ricu} & added & total \\
\hline
treatment indicators   &  0 & 34 &  34 \\
chemistry              & 21 &  4 &  25 \\
outcome                & 19 &  4 &  23 \\
respiratory            & 12 &  9 &  21 \\
hematology             & 20 &  0 &  20 \\
medications            & 17 &  0 &  17 \\
vitals                 &  6 &  9 &  15 \\
continuous treatments  &  0 & 12 &  12 \\
blood gas              & 10 &  0 &  10 \\
demographics           &  6 &  2 &   8 \\
neurological           &  7 &  0 &   7 \\
output                 &  2 &  5 &   7 \\
other                  &  0 &  6 &   6 \\
codes                  &  0 &  2 &   2 \\
microbiology           &  1 &  0 &   1 \\
\hline
\textbf{total}         & \textbf{121} & \textbf{87} & \textbf{208} \\
\hline
\end{tabular}
\end{table}

\noindent The full list of the 208 concepts, with category, description, unit, class, OMOP concept and the sources in which each is available, is generated from the concept dictionary and provided in the pricu-paper repository (\url{https://github.com/ratschlab/pricu-paper}). The documentation of \texttt{pricu} lists the same concepts.

\section{Validation protocol}\label{sec:protocol}

\subsection{Environments}
The reference was \texttt{ricu} 0.6.3 installed from the CRAN source package into a dedicated R environment (R 4.3.3, \texttt{data.table} 1.17.8, \texttt{fst} 0.9.8).
\texttt{pricu} ran under Python 3.11 with \texttt{polars} 2.1.0 and \texttt{pyarrow} 24.0.0.
The comparison ran on the released version 0.1.0 of \texttt{pricu}.
It covers MIMIC-IV versions 2.2 and 3.1.
Their configurations in \texttt{pricu} differ only in the download address and the expected row counts, so the same configuration of \texttt{ricu} reads both (Section~\ref{sec:origin}).
Each tool imported the raw files with its own import function.
Polars used at most eight threads.
The comparisons ran one source at a time.

\subsection{The two tests}
\textbf{Concept test.} We loaded one concept at a time with default arguments and a time step of one hour.
We used \texttt{load\_concepts} in R and \texttt{load\_concept} in Python.
We matched the resulting rows by identifier and time.
The concept test also covers the SOFA score (\texttt{sofa}), the 24-hour urine output (\texttt{urine24}), \texttt{sofa4} and \texttt{pf\_ratio}.
The comparison suite of \texttt{pricu} 0.1.0 tests these four on the per-stay grid only, so the run from the pricu-paper repository adds them to the concept test.
Without a stay window, the SOFA scores are a known failure case, because \texttt{pricu} limits gap filling to one year by default (Section~\ref{sec:diff}).
\texttt{urine24} was left out because of a defect of \texttt{ricu} that the reference corrects (Section~\ref{sec:patches}).
It and \texttt{pf\_ratio} now pass, so a later version of \texttt{pricu} will test them in its concept test again.

\textbf{Per-stay test.} We loaded each time-dependent concept through \texttt{extract\_ts} (with \texttt{clip=True} and without \texttt{pricu}'s default limits for very long stays), which restricts the data to the window of each ICU stay and places it on a regular grid.
We built the R reference from \texttt{load\_concepts} and the corresponding grid functions of \texttt{ricu}.
We tested each of the 113 time-dependent concepts of \texttt{ricu} on an hourly grid.
We also tested heart rate, mean arterial pressure and the SOFA score on a 30-minute grid.
Three more tests compared the table of stay windows and two multi-concept tables: three concepts loaded together, and six concepts with age and sex placed on the per-stay grid in one call.

\subsection{Criteria}
In the concept test, a numerical value agrees if $|r-p| \le 10^{-4}$ or $|r-p| / \max(|r|,|p|) \le 10^{-4}$, where $r$ and $p$ are the values from R and Python.
In the per-stay test, it agrees if $|r-p| \le 10^{-4} + 10^{-4}|r|$.
Other values must be equal.
The concept test allows disagreements in up to 0.2\% of the compared values, and always in at least one value.
The numbers of rows may differ by at most 1\% of the rows of \texttt{ricu}.
The per-stay test allows value disagreements in up to 0.1\% of the cells filled by both tools.
It also allows up to 2\% of the cells to be filled by only one tool.
Each of these two limits allows at least eight cells.
The same criteria apply to every concept and source, and there are no per-concept exceptions.
The row sets are compared separately: we report for every pair whether the two tables contain exactly the same keys.
A pair for which \texttt{ricu} returns no data or stops with an error counts as not compared only if \texttt{pricu} also returns no data, and fails otherwise.

\subsection{Corrections applied to the reference}\label{sec:patches}
We replaced six functions of \texttt{ricu} 0.6.3 in the R session that generated the reference.
The installed package remained unchanged.
Each replacement checks that it is applied to the expected version of the function.
\begin{enumerate}
  \item \textbf{Cap on infusion segments (\texttt{trunc\_time}).} The function that limits the length of an infusion segment to six hours computes the limited values but returns its input unchanged.
        The rate concepts of vasopressors, the concepts derived from them and the SOFA score are affected in MIMIC-III, eICU and HiRID and their demo subsets.
        \texttt{pricu} applies the limit.
        This defect is reported in \texttt{ricu} issue \#52. Pull request \#53 makes the same change and is not merged.
  \item \textbf{Time origin in AUMCdb.} Times in this database are stored relative to the first admission of a patient.
        \texttt{ricu} does not subtract the start of the current admission, so times of readmissions are shifted.
        \texttt{pricu} relates times to the current admission.
        This defect is reported in \texttt{ricu} issue \#20. Pull request \#51 proposes a fix and is not merged.
  \item \textbf{Merging of intervals (\texttt{merge\_ranges}).} \texttt{ricu} merges each interval with the first interval it overlaps.
        This can leave a chain of overlapping intervals partly unmerged.
        Concepts that require an infusion of at least one hour then lose parts of continuous infusions.
        \texttt{pricu} combines each chain of overlapping intervals into a single interval.
        We found no public report of this defect. Issue \#26 of \texttt{ricu} concerned a different, fixed defect of the same function.
  \item \textbf{Filling of gaps (\texttt{fill\_gaps}).} The end of the grid of a stay is taken from a value that is a duration, so the grid ends too early or too late when the data of a stay do not start at time zero.
        This affects the SOFA score and the Sepsis-3 concept.
        Issue \#61 of \texttt{ricu} names this cause for the 24-hour urine output (item 6). Pull request \#62 corrects only \texttt{urine24}. It does not change \texttt{fill\_gaps}.
  \item \textbf{Vasopressor indicator in HiRID (\texttt{vaso\_ind}).} The function requires the durations of four vasopressors, but HiRID has no mapping for one of them, so \texttt{ricu} returns no result.
        \texttt{pricu} combines the available durations.
        The indicator then covers norepinephrine, dobutamine and epinephrine, and dopamine counts as not given.
        This correction is applied for HiRID only.
        We found no public report of this defect.
  \item \textbf{Grid of the 24-hour urine output (\texttt{urine24}).} The time range of a stay is summarized as its first time and a duration, and the duration is then used as the end time when the hourly grid is built.
        The grid therefore starts at the time of the first measurement and ends at the time of the last measurement minus the time of the first.
        A stay whose last measurement comes before twice the time of the first gets no values.
        A stay whose first measurement precedes admission gets extra hours after its last measurement.
        \texttt{pricu} builds the grid from the first to the last time.
        This defect is reported in \texttt{ricu} issue \#61. Pull request \#62 proposes a fix and is not merged.
\end{enumerate}
The magnesium conversion of Section~\ref{sec:origin} is corrected in the same way in the dictionary of the reference.
At the time of writing, none of the six corrections is part of a \texttt{ricu} release or of its main branch.
For the three defects without a proposed fix (items 3 to 5), we will submit our corrections as pull requests to \texttt{ricu} (\url{https://github.com/eth-mds/ricu}).

For the 87 added concepts, the reference adds their definitions to the dictionary of \texttt{ricu} in memory, together with the callback functions they need from the R implementation used for ICareFM.
Three functions of \texttt{ricu} are extended in the same way, not corrected: the aggregation function (\texttt{dt\_gforce}) gains list and concatenation aggregation, the rate units of eICU (\texttt{eicu\_rate\_units}) gain a per-hour option, and regular-expression items (\texttt{rgx\_itm}) use Perl-compatible regular expressions.
These extensions were active in the whole comparison, including the 121 concepts of \texttt{ricu} (Section~\ref{sec:results}).

All R sessions ran in the UTC time zone, because \texttt{ricu} computes the origin of the patient-level identifier in MIMIC-IV in local time.

\subsection{Corrections for SICdb}\label{sec:sic}
\texttt{ricu} 0.6.3 handles SICdb incorrectly in four places.
The corrections below are applied in \texttt{pricu} and in memory in the reference, in the same way as those of Section~\ref{sec:patches}.
\begin{enumerate}
  \item \textbf{Time frame.} SICdb times are seconds since the first admission of a stay to a ward, which can precede the ICU admission by a surgery.
        \texttt{ricu} 0.6.3 starts the ICU stay at the ICU admission but loads data without this shift, so data and stay windows are in different time frames.
        It also adds the ICU offset a second time when moving to the patient level, ignores the offset that places a stay on the patient timeline, and returns several origins per patient.
        In the corrected version, times count from the ICU admission and a stay ends at its recorded end.
        The patient timeline starts at the first admission and places each stay by its offset.
        It ends at the latest known time of death.
        Data are always attributed through their stay.
        Each time difference is computed in seconds and then rounded down to whole minutes, once.
  \item \textbf{Infusion durations.} SICdb ends a medication row at each change of rate and starts a new one, and it has no infusion identifier.
        \texttt{ricu} computes one duration per stay, from the first to the last row of a drug.
        \texttt{pricu} joins rows that touch or overlap into one infusion and computes a duration for each infusion.
  \item \textbf{qSOFA with an empty component.} When one component has no data in a source, \texttt{ricu} fails. This is the case for the Glasgow Coma Scale in SICdb, for which the dictionary has no item.
        The corrected function leaves the empty component out.
        In SICdb, the criterion for altered mentation therefore never counts, because it uses the Glasgow Coma Scale.
        This lowers the maximum score in SICdb from 3 to 2.
  \item \textbf{Import.} The reference uses the column names of Section~\ref{sec:origin} and skips the per-minute column.
\end{enumerate}
We found no public report of these defects except issue \#64.
We compared SICdb 1.0.6, the version that \texttt{ricu} 0.6.3 supports.
Version 1.0.7 recalculated the offsets that place a stay on the patient timeline, which affects patient-level results only.
Support for version 1.0.8 will follow.

\section{Results per source}\label{sec:results}

Supplementary Figure~\ref{fig:parity} shows the outcome of both tests for every concept and source.
Pairs count MIMIC-IV 2.2 and 3.1 separately, so each concept has ten possible pairs.
Of the 1,210 possible pairs of the concepts of \texttt{ricu}, 89 have no mapping in the source.
In 12 more, neither tool extracted data.
Of the 1,109 compared pairs of the concept test, 1,107 passed and 1,105 had identical rows.
The SOFA score failed the concept test in eICU and AUMCdb, where \texttt{pricu} returned 6.9\% and 17\% fewer rows than \texttt{ricu}.
In MIMIC-IV 2.2 and 3.1 it passed with 0.4\% and 0.6\% fewer rows.
The cause is \texttt{pricu}'s default limit on gap filling (Section~\ref{sec:diff}).
In some stays of these databases, the data span more than a year.
\texttt{ricu} fills the hourly grid of the SOFA score over this whole span.
\texttt{pricu} limits it to one year, anchored at the start of the stay.
In the benchmark, where the limit was turned off, both tools returned the same number of rows (Section~\ref{sec:bench}).
Within the ICU stays, the SOFA score passed the per-stay test in every source.
All 1,043 pairs of the per-stay test passed.
In 11 of them, neither tool had a value within the ICU stays.

Five pairs of concept and source had values beyond the tolerance.
All five passed, because the fraction of these values was within the allowed limit.
The early warning score \texttt{mews} had 14 such values in MIMIC-IV 3.1, nine in MIMIC-IV 2.2 and two in MIMIC-III.
In AUMCdb, \texttt{mech\_vent} and \texttt{vent\_ind} had one each. See Section~\ref{sec:diff}.

For the four interval concepts (\texttt{dex}, \texttt{ett\_gcs}, \texttt{mech\_vent}, \texttt{vent\_ind}) the grids of both tools had the same rows and the same number of filled cells in every source.
Values agreed for three of the four interval concepts.
For the categorical concept \texttt{mech\_vent}, the two tools may keep a different interval when several start in the same hour.
This affected 79 of 2.21 million cells in MIMIC-IV 2.2, 79 of 2.69 million in MIMIC-IV 3.1, 28 of 1.72 million in AUMCdb and 5 of 0.82 million in HiRID.
Outside the interval concepts, only \texttt{mews} had cells beyond the tolerance: 14 in MIMIC-IV 3.1, nine in MIMIC-IV 2.2 and two in MIMIC-III, as many as in the concept test.

The table of stay windows and the two multi-concept tables also agreed in every source.
In addition, we compared 14 core concepts at time steps of 15 minutes and one hour (280 tests) and the tables of identifiers with their time windows (34 tests).
All 314 tests passed.

\section{Results for the added concepts}\label{sec:results-added}
The 87 added concepts were compared in the same way, against \texttt{ricu} with their R definitions added in memory (Section~\ref{sec:patches}).
Supplementary Figure~\ref{fig:parity-added} shows the outcome for every added concept and source.
Of the 870 possible pairs of the added concepts, 84 have no mapping in the source.
In 13 more, neither tool extracted data.
Of the 773 compared pairs, 771 passed and 756 had identical rows.
As for the SOFA score, \texttt{sofa4} failed in eICU and AUMCdb and passed with fewer rows in MIMIC-IV 2.2 and 3.1.
Within the ICU stays, its results matched those of the SOFA score.
In 13 other pairs, a small share of rows had no partner in the other tool.
This concerns \texttt{rel\_urine\_rate} in every source and \texttt{fluid\_ind}, \texttt{nonop\_pain\_ind} and \texttt{pain\_killer\_ind} in eICU.
One pair had a value beyond the tolerance: \texttt{vent\_window} in AUMCdb.
All 720 per-stay tests of the added concepts passed.
In 13 of them, neither tool had a value.

\section{Differences from ricu 0.6.3}\label{sec:diff}

\subsection{Accepted numerical differences}
\begin{itemize}
  \item \textbf{Temperature conversion and \texttt{mews}.} Polars divides by a constant by multiplying with its reciprocal, which can differ from the division in R in the last binary digit.
        A temperature converted from Fahrenheit can therefore fall on the other side of a threshold of the score.
        This explains the values of \texttt{mews} beyond tolerance.
        We did not add code to reproduce the rounding of R.
  \item \textbf{Negative times in AUMCdb.} For times before admission that are not whole minutes, our correction of the time origin in the reference rounds down, whereas \texttt{pricu} truncates towards zero like \texttt{ricu}.
        One value each of \texttt{mech\_vent}, \texttt{vent\_ind} and \texttt{vent\_window} is affected.
  \item \textbf{Ties in \texttt{mech\_vent}} on the per-stay grid (Section~\ref{sec:results}).
\end{itemize}

\subsection{Deliberate differences in behavior}
\begin{itemize}
  \item \textbf{MIMIC-IV demo.} \texttt{ricu} 0.6.3 has no \texttt{miiv\_demo} source.
        \texttt{pricu} adds a configuration for the MIMIC-IV demo.
        It copies the MIMIC-IV mappings of all 89 of the 121 concepts that have one, as \texttt{ricu} does for its other demos.
  \item The corrections of Sections~\ref{sec:patches} and~\ref{sec:sic}: \texttt{pricu} behaves like the corrected reference.
  \item \textbf{Limits on the time grid.} When \texttt{pricu} fills the gaps of a grid, it limits the grid of each stay to one year (365 days), anchored at the start of the stay (\texttt{TsTable.fill\_gaps}, argument \texttt{max\_grid\_span}).
        Among the concepts, only the two SOFA scores fill gaps.
        By default, \texttt{extract\_ts} limits per-stay grids to 183 days (about half a year).
        Setting \texttt{max\_grid\_span} to \texttt{None} disables both limits.
        The two limits bound memory use when time stamps fall far outside a stay.
        With these limits, \texttt{pricu} returned fewer rows than \texttt{ricu} for the SOFA score without a stay window in the concept test (Section~\ref{sec:results}).
        Without the limits, as in the benchmark, both tools returned the same number of rows.
  \item \textbf{Errors.} \texttt{pricu} raises an error when a configured column is missing in the data. \texttt{load\_concept} also raises an error when a concept has no items for a source; \texttt{load\_concepts}, \texttt{extract\_ts} and \texttt{export\_meds} log such a concept with a warning and leave it out.
  \item \textbf{Column names.} The time column is always called \texttt{time} and the duration column \texttt{duration}, whereas \texttt{ricu} keeps source-specific names.
  \item \textbf{Time zone.} Patient-level origins in MIMIC-IV are computed in UTC.
\end{itemize}

\subsection{Issues of the ricu 0.6.3 dictionary that were kept}
\texttt{pricu} uses the MIMIC-IV mappings of \texttt{ricu} unchanged and so reproduces two known issues.
The oxygen saturation concepts include a source item that records an alarm limit.
The antibiotics concept also counts antiviral and antifungal drugs.
The alarm item was noted in \texttt{ricu} issue \#16.
Pull request \#17 removed it but was closed without merging.
We kept both issues for comparability with \texttt{ricu}.
We plan to correct them in a later version of \texttt{pricu}.
HiRID does not provide microbiology sample data, and SICdb has no microbiology table.
Body fluid sampling (\texttt{samp}) is therefore not available in either.
The suspected infection and Sepsis-3 concepts are empty for both databases in both tools.
The dictionary of \texttt{ricu} maps no item of the Glasgow Coma Scale and no ventilation item for SICdb.
In SICdb, the SOFA score therefore has no neurological points.
Its respiratory component reaches at most two points, because higher points require ventilation.

\section{Functions of pricu without a counterpart in the comparison}\label{sec:ext}

The following functions are tested by unit and integration tests but were not compared with \texttt{ricu}.
\begin{itemize}
  \item \textbf{\texttt{apply\_exclusions}} applies a sequence of exclusion criteria to a cohort and returns the remaining stays with a table of the numbers excluded at each step.
  \item \textbf{Parallel loading (\texttt{n\_workers}).} Concepts can be loaded in several worker threads.
        On the demo sources, parallel and serial loading gave identical results.
        \texttt{ricu} has no parallel loading.
  \item \textbf{\texttt{download\_src}} and the command \texttt{pricu download}.
        AUMCdb is not downloaded: it is obtained from its provider and placed in the data directory by hand.
  \item \textbf{\texttt{export\_meds}, \texttt{validate\_meds}.} Export of concepts as a dataset in the MEDS format \cite{mcdermott2025meds}.
        Exports of the MIMIC-III demo and the eICU demo passed the validation of the \texttt{meds} package (version 0.4).
        Sources without calendar dates (eICU, AUMCdb, SICdb) are written with a synthetic start date for each subject.
        No export of a full database has been measured.
  \item \textbf{OMOP links.} Each of the 121 concepts of \texttt{ricu} has an \texttt{omop} entry.
        Links for the extended concept set are in progress.\footnote{\url{https://github.com/ratschlab/pricu/issues/12}}
        The links use the OMOP vocabulary version v5.0 27-FEB-25.
        Each entry records the identifier, vocabulary, code, name and domain of a standard concept and the type of match.
        There are 96 exact, 10 broader and 13 related matches, and two concepts have no suitable standard concept.
        A broader concept is more general than the \texttt{pricu} concept, which is a case of it (the norepinephrine infusion rate and the ingredient norepinephrine). A related concept is only associated with it (the duration of a norepinephrine infusion and norepinephrine).
        The MEDS export writes exact and broader links as parent codes and keeps related links as information only.
        The \texttt{omopid} field of \texttt{ricu} is kept unchanged (107 concepts have one).
        Concept loading does not read these entries. Only the MEDS export does.
  \item \textbf{Dataset versions.} Version folders, the default version and the check of tables, columns and row counts on import are covered by unit and integration tests.
        \texttt{ricu} has no dataset versions.
       
\end{itemize}

\section{Reproducing the comparison}

The pricu-paper repository pins the Python environment and the R environment (R 4.3.3 from conda-forge, with \texttt{ricu} 0.6.3 installed from the CRAN archive and checked against its published checksum).
\texttt{make comparison SET=demo} runs the comparison on the three demo datasets. It needs only open data and reproduces the demo columns of Supplementary Figures~\ref{fig:parity} and \ref{fig:parity-added}.
\texttt{make comparison SET=full} runs the comparison on the full databases.
It needs credentialed access to each database and about 80\,GB of memory.
The outcomes of a run can be written to the parity matrices behind Supplementary Figures~\ref{fig:parity} and \ref{fig:parity-added} (\texttt{PARITY=1}).
The repository holds a provenance record of the final run (commits, versions and test counts per run).
The benchmark of Section~\ref{sec:bench} and the data behind Figure~1B and C come from the pricu-paper repository (\url{https://github.com/ratschlab/pricu-paper}, archived at \url{https://doi.org/10.5281/zenodo.25641672}), which pins one \texttt{pricu} version and runs end to end on the demo datasets (\texttt{make demo}) and on credentialed data (\texttt{make bench}, \texttt{make aggregates}, \texttt{make figures}).

\subsection{Software tests}
\texttt{pricu} has more than 3,000 unit tests and about 85 integration tests on the open demo datasets, which together cover 94\% of the code lines.
The comparison with \texttt{ricu} on the demo datasets, which continuous integration also runs, raises this to 95\%, and the comparison on the full databases to 98\%.
Continuous integration runs the unit tests on Linux with Python 3.11 to 3.14 and on macOS with Python 3.13.
The integration tests and the comparison on the demo datasets run on Linux with Python 3.11.
\texttt{pricu} was also tested on macOS. Windows is not explicitly supported.

\section{Run time and memory}\label{sec:bench}

\textbf{Design.} Both tools ran on the same machine and raw files, where each used its own importer (\texttt{ricu} writes fst files, \texttt{pricu} Parquet).
Each stage ran in a fresh process. MIMIC-IV was benchmarked in version 2.2.
We timed the import of one source.
We measured three loading tasks separately, each at a one-hour time step: heart rate, a set of 20 directly mapped vital signs and laboratory values, and the SOFA score.
The 20 concepts are \texttt{hr}, \texttt{map}, \texttt{sbp}, \texttt{dbp}, \texttt{resp}, \texttt{o2sat}, \texttt{temp}, \texttt{glu}, \texttt{lact}, \texttt{crea}, \texttt{bili}, \texttt{plt}, \texttt{wbc}, \texttt{hgb}, \texttt{na}, \texttt{k}, \texttt{ph}, \texttt{po2}, \texttt{pco2} and \texttt{fio2}.
All of them are mapped in the six databases.
We also measured the per-stay grid extraction of these 20 concepts and the SOFA score, on an hourly grid over every ICU stay, with age and sex as static variables.
The workloads are defined in \texttt{benchmarks/workloads.json} of \texttt{pricu} 0.1.0.
The thread counts were one and eight for both tools (Polars, and \texttt{data.table} with \texttt{fst}), plus \texttt{pricu} with four worker threads as a separate column.
For each stage, we measured wall time and peak resident memory of its process.
We report the mean and standard deviation of three repeats.
The page cache was warm for both tools.
For loading and grid extraction the reference was \texttt{ricu} 0.6.3 with the corrections of Section~\ref{sec:patches}. The import is not affected by them.
Stock \texttt{ricu} cannot import SICdb, so its SICdb import also ran with the corrections.
\texttt{pricu}'s default limits for very long stays were turned off (Section~\ref{sec:diff}).
Every result records the machine (hardware, operating system, storage, software versions).

\textbf{Machines.} The main run was on a Mac workstation, a Mac Studio (Table~\ref{tab:bench-machine}).
On the Linux server, the three runs of each stage used three virtual machines of the same type, with 10 CPUs available to the jobs (Table~\ref{tab:bench-linux-machine}).

\textbf{Summary.} The following numbers are for eight threads.
On the Mac workstation, \texttt{pricu} imported the raw files 8.1 (HiRID) to 20 (MIMIC-III) times faster than \texttt{ricu}.
It loaded the SOFA score 4.3 to 11 times faster and extracted per-stay grids 4.3 to 8.6 times faster.
On the Linux server, \texttt{pricu} imported the raw files 1.9 to 6.7 times faster.
It loaded the SOFA score 3.7 to 8.9 times faster and extracted per-stay grids 3.4 to 8.0 times faster.
SICdb gave the smallest factors for the SOFA score and the grids on both machines.
For the import, \texttt{pricu} needed less memory than \texttt{ricu} for every database except HiRID.
The largest reduction was for SICdb, where \texttt{ricu} used six times as much.
For HiRID, \texttt{pricu} used 25\,GB and \texttt{ricu} 22\,GB on the Mac workstation, and 13\,GB and 10\,GB on the Linux server.
For loading and grids, its peak memory was at most 1.4 times that of \texttt{ricu} on the Mac workstation and at most 2.7 times on the Linux server.
Four worker threads made loading 20 concepts and extracting grids a further 1.3 to 2.1 times faster (median 1.8) and used 1.0 to 2.9 times the memory (median 1.4).
The worker threads run in one process and share its eight Polars threads.
To keep memory use lower, the grid extraction of eICU was not run with four workers.

\textbf{Results.} Tables~\ref{tab:bench-time} and \ref{tab:bench-memory} give wall time and peak memory for all workloads, sources and thread settings on the Mac workstation, Tables~\ref{tab:bench-linux-time} and \ref{tab:bench-linux-memory} on the Linux server.

\begin{table*}[!tp]
\centering
\begin{minipage}[t]{0.485\textwidth}
\centering\footnotesize
\caption{Mac workstation: machine and software of the benchmark run (Mac Studio, Apple M3 Ultra, 256 GB, macOS 27.3).}
\label{tab:bench-machine}
\begin{tabular}{@{}l>{\raggedright\arraybackslash}p{0.49\linewidth}@{}}
\toprule
Machine id & m3ultra-256g \\
Model & Mac Studio Mac15,14 \\
CPU & Apple M3 Ultra \\
Sockets / NUMA nodes & 1 / 1 \\
Physical cores & 32 (24 Performance + 8 Efficiency) \\
Logical CPUs / SMT & 32 / off \\
RAM & 256 GB \\
Firmware & 20457.60.77.501.2 \\
OS & macOS 27.3 (26C5047e) \\
Kernel / architecture & 27.3.0 / arm64 \\
Storage & APPLE SSD AP4096Z, apfs, SSD \\
pricu & 0.1.0 (b11e45e) \\
Python / Polars / PyArrow & 3.11.18 / 2.1.0 / 24.0.0 \\
Polars runtime & rt32 \\
R / ricu & 4.3.3 / 0.6.3 \\
data.table / fst / readr & 1.17.8 / 0.9.8 / 2.1.5 \\
BLAS & libopenblas.0.dylib \\
OpenMP (data.table / fst) & yes / yes \\
Page cache & warm \\
Low power mode & off \\
Runs & 413 (ricu 2026-12-02 to 2026-12-17; pricu 2026-12-17 to 2026-12-18) \\
\bottomrule
\end{tabular}
\end{minipage}
\hfill
\begin{minipage}[t]{0.485\textwidth}
\centering\footnotesize
\caption{Linux server: machine and software of the benchmark run (OpenStack Foundation OpenStack Nova, AMD EPYC-Milan Processor, 1 TB, Ubuntu 24.04.5 LTS).}
\label{tab:bench-linux-machine}
\begin{tabular}{@{}l>{\raggedright\arraybackslash}p{0.49\linewidth}@{}}
\toprule
Machine id & epycmilan-62v-1t \\
Model & OpenStack Foundation OpenStack Nova \\
CPU & AMD EPYC-Milan Processor \\
Sockets / NUMA nodes & 62 / 1 \\
Physical cores & 62 \\
Logical CPUs / SMT & 62 / off \\
L3 cache & 2 GiB \\
RAM & 1 TB \\
Firmware & 1.15.0-1 \\
OS & Ubuntu 24.04.5 LTS \\
Kernel / architecture & 6.8.0 / x86\_64 \\
Storage & xfs, node-local SATA SSD \\
pricu & 0.1.0 (b11e45e) \\
Python / Polars / PyArrow & 3.11.14 / 2.1.0 / 24.0.0 \\
Polars runtime & rt32 \\
R / ricu & 4.3.3 / 0.6.3 \\
data.table / fst / readr & 1.17.8 / 0.9.8 / 2.1.5 \\
BLAS & libopenblasp-r0.3.32.so \\
OpenMP (data.table / fst) & yes / yes \\
Page cache & warm \\
CPUs available to the jobs & 10 \\
Machines & 3 virtual machines of the same type, one run each \\
Runs & 453 (ricu 2026-12-02 to 2026-12-17; pricu 2026-12-17 to 2026-12-18) \\
\bottomrule
\end{tabular}
\end{minipage}
\end{table*}
\begin{table*}[p]
\centering\footnotesize
\caption{Mac workstation: wall time per stage, ricu vs pricu. Mac Studio, Apple M3 Ultra, 256 GB, macOS 27.3. Mean $\pm$ SD of $n = 3$ runs.}
\label{tab:bench-time}
\begin{tabular}{llllrllrl}
\toprule
 & & & & & & & & 8 threads, \\
 & & \multicolumn{3}{c}{8 threads} & \multicolumn{3}{c}{1 thread} & 4 workers \\
\cmidrule(lr){3-5}\cmidrule(lr){6-8}\cmidrule(l){9-9}
Dataset & Workload & ricu & pricu & ratio & ricu & pricu & ratio & pricu \\
\midrule
MIMIC-III & Import & 34.2 $\pm$ 0.1 min & 1.70 $\pm$ 0.01 min & 20.2 & 50.1 $\pm$ 0.1 min & 3.96 $\pm$ 0.00 min & 12.6 &  \\
 & Load Heart Rate & 4.91 $\pm$ 0.21 s & 1.19 $\pm$ 0.01 s & 4.1 & 5.70 $\pm$ 0.00 s & 2.68 $\pm$ 0.03 s & 2.1 &  \\
 & Load 20 concepts & 46.7 $\pm$ 0.0 s & 7.97 $\pm$ 0.04 s & 5.9 & 1.18 $\pm$ 0.00 min & 22.2 $\pm$ 0.1 s & 3.2 & 5.04 $\pm$ 0.07 s \\
 & Load SOFA & 2.42 $\pm$ 0.01 min & 16.2 $\pm$ 0.2 s & 9.0 & 2.88 $\pm$ 0.01 min & 32.0 $\pm$ 0.2 s & 5.4 &  \\
 & Per-stay grid & 3.24 $\pm$ 0.00 min & 24.7 $\pm$ 0.1 s & 7.9 & 4.16 $\pm$ 0.01 min & 57.0 $\pm$ 0.1 s & 4.4 & 14.3 $\pm$ 0.2 s \\
\addlinespace
MIMIC-IV 2.2 & Import & 49.4 $\pm$ 0.0 min & 2.68 $\pm$ 0.01 min & 18.4 & 1.32 $\pm$ 0.00 h & 6.05 $\pm$ 0.01 min & 13.1 &  \\
 & Load Heart Rate & 3.86 $\pm$ 0.22 s & 0.98 $\pm$ 0.01 s & 3.9 & 4.84 $\pm$ 0.01 s & 1.99 $\pm$ 0.01 s & 2.4 &  \\
 & Load 20 concepts & 41.0 $\pm$ 0.2 s & 8.40 $\pm$ 0.01 s & 4.9 & 1.01 $\pm$ 0.00 min & 21.1 $\pm$ 0.1 s & 2.9 & 5.19 $\pm$ 0.07 s \\
 & Load SOFA & 2.15 $\pm$ 0.19 min & 14.8 $\pm$ 0.1 s & 8.7 & 2.32 $\pm$ 0.01 min & 22.2 $\pm$ 0.0 s & 6.3 &  \\
 & Per-stay grid & 2.74 $\pm$ 0.03 min & 24.3 $\pm$ 0.2 s & 6.8 & 3.37 $\pm$ 0.02 min & 46.2 $\pm$ 0.0 s & 4.4 & 14.8 $\pm$ 0.3 s \\
\addlinespace
eICU & Import & 17.1 $\pm$ 0.1 min & 1.22 $\pm$ 0.00 min & 14.0 & 33.9 $\pm$ 0.7 min & 2.98 $\pm$ 0.00 min & 11.4 &  \\
 & Load Heart Rate & 14.5 $\pm$ 0.6 s & 5.49 $\pm$ 0.02 s & 2.6 & 25.4 $\pm$ 0.4 s & 17.9 $\pm$ 0.0 s & 1.4 &  \\
 & Load 20 concepts & 2.95 $\pm$ 0.10 min & 39.1 $\pm$ 0.1 s & 4.5 & 4.91 $\pm$ 0.31 min & 2.11 $\pm$ 0.00 min & 2.3 & 27.2 $\pm$ 0.5 s \\
 & Load SOFA & 6.50 $\pm$ 0.04 min & 36.9 $\pm$ 0.5 s & 10.6 & 7.40 $\pm$ 0.03 min & 1.41 $\pm$ 0.02 min & 5.3 &  \\
 & Per-stay grid & 9.22 $\pm$ 0.02 min & 1.30 $\pm$ 0.01 min & 7.1 & 11.9 $\pm$ 0.0 min & 3.61 $\pm$ 0.03 min & 3.3 &  \\
\addlinespace
HiRID & Import & 12.0 $\pm$ 0.3 min & 1.48 $\pm$ 0.02 min & 8.1 & 35.6 $\pm$ 0.1 min & 3.23 $\pm$ 0.01 min & 11.0 &  \\
 & Load Heart Rate & 13.5 $\pm$ 0.3 s & 3.15 $\pm$ 0.01 s & 4.3 & 19.0 $\pm$ 0.3 s & 5.81 $\pm$ 0.11 s & 3.3 &  \\
 & Load 20 concepts & 2.00 $\pm$ 0.00 min & 17.0 $\pm$ 0.2 s & 7.0 & 3.01 $\pm$ 0.02 min & 35.1 $\pm$ 1.3 s & 5.1 & 9.09 $\pm$ 0.25 s \\
 & Load SOFA & 1.88 $\pm$ 0.01 min & 10.8 $\pm$ 0.0 s & 10.4 & 2.52 $\pm$ 0.01 min & 16.1 $\pm$ 0.0 s & 9.4 &  \\
 & Per-stay grid & 3.79 $\pm$ 0.06 min & 28.8 $\pm$ 0.3 s & 7.9 & 5.37 $\pm$ 0.03 min & 55.8 $\pm$ 1.4 s & 5.8 & 14.2 $\pm$ 0.2 s \\
\addlinespace
AUMCdb & Import & 57.1 $\pm$ 0.3 min & 5.67 $\pm$ 0.02 min & 10.1 & 1.21 $\pm$ 0.02 h & 9.61 $\pm$ 0.02 min & 7.5 &  \\
 & Load Heart Rate & 10.1 $\pm$ 0.3 s & 2.20 $\pm$ 0.02 s & 4.6 & 13.1 $\pm$ 0.2 s & 3.84 $\pm$ 0.02 s & 3.4 &  \\
 & Load 20 concepts & 1.92 $\pm$ 0.01 min & 13.6 $\pm$ 0.0 s & 8.5 & 2.58 $\pm$ 0.01 min & 26.0 $\pm$ 0.1 s & 5.9 & 7.43 $\pm$ 0.10 s \\
 & Load SOFA & 1.71 $\pm$ 0.00 min & 12.1 $\pm$ 0.0 s & 8.5 & 2.00 $\pm$ 0.01 min & 17.3 $\pm$ 0.0 s & 6.9 &  \\
 & Per-stay grid & 3.74 $\pm$ 0.01 min & 26.1 $\pm$ 0.2 s & 8.6 & 4.72 $\pm$ 0.03 min & 44.5 $\pm$ 0.1 s & 6.4 & 12.2 $\pm$ 0.2 s \\
\addlinespace
SICdb & Import & 3.58 $\pm$ 0.08 min & 11.6 $\pm$ 0.0 s & 18.5 & 6.23 $\pm$ 0.13 min & 17.2 $\pm$ 0.0 s & 21.8 &  \\
 & Load Heart Rate & 1.73 $\pm$ 0.27 s & 0.42 $\pm$ 0.00 s & 4.1 & 1.73 $\pm$ 0.01 s & 0.67 $\pm$ 0.00 s & 2.6 &  \\
 & Load 20 concepts & 12.9 $\pm$ 0.1 s & 2.64 $\pm$ 0.06 s & 4.9 & 21.3 $\pm$ 0.0 s & 6.54 $\pm$ 0.05 s & 3.3 & 1.74 $\pm$ 0.02 s \\
 & Load SOFA & 39.1 $\pm$ 0.0 s & 9.09 $\pm$ 0.08 s & 4.3 & 46.5 $\pm$ 0.3 s & 9.17 $\pm$ 0.02 s & 5.1 &  \\
 & Per-stay grid & 52.1 $\pm$ 0.1 s & 12.0 $\pm$ 0.0 s & 4.3 & 1.15 $\pm$ 0.00 min & 16.6 $\pm$ 0.1 s & 4.2 & 9.39 $\pm$ 0.42 s \\
\bottomrule
\end{tabular}
\par\smallskip\parbox{\linewidth}{\scriptsize Threads: \texttt{POLARS\_MAX\_THREADS} (pricu); data.table, fst and readr threads (ricu). pricu \texttt{n\_workers} = 1 except in the 4-workers column. ricu import is stock ricu (SICdb: patched, stock ricu cannot import it); ricu load and grid are patched (corrections applied in memory). Ratio: ricu / pricu mean. Empty: not part of the benchmark.}
\end{table*}
\begin{table*}[p]
\centering\footnotesize
\caption{Mac workstation: peak memory (resident set size) per stage, ricu vs pricu. Mac Studio, Apple M3 Ultra, 256 GB, macOS 27.3. Mean $\pm$ SD of $n = 3$ runs.}
\label{tab:bench-memory}
\begin{tabular}{llllrllrl}
\toprule
 & & & & & & & & 8 threads, \\
 & & \multicolumn{3}{c}{8 threads} & \multicolumn{3}{c}{1 thread} & 4 workers \\
\cmidrule(lr){3-5}\cmidrule(lr){6-8}\cmidrule(l){9-9}
Dataset & Workload & ricu & pricu & ratio & ricu & pricu & ratio & pricu \\
\midrule
MIMIC-III & Import & 40.1 $\pm$ 0.2 GB & 8.82 $\pm$ 0.04 GB & 4.5 & 40.0 $\pm$ 0.1 GB & 6.64 $\pm$ 0.04 GB & 6.0 &  \\
 & Load Heart Rate & 2.68 $\pm$ 0.01 GB & 2.52 $\pm$ 0.01 GB & 1.1 & 2.64 $\pm$ 0.04 GB & 1.90 $\pm$ 0.18 GB & 1.4 &  \\
 & Load 20 concepts & 10.9 $\pm$ 0.1 GB & 4.52 $\pm$ 0.17 GB & 2.4 & 11.1 $\pm$ 0.3 GB & 4.08 $\pm$ 0.02 GB & 2.7 & 5.79 $\pm$ 0.25 GB \\
 & Load SOFA & 10.4 $\pm$ 0.1 GB & 10.4 $\pm$ 0.0 GB & 1.0 & 10.1 $\pm$ 0.3 GB & 8.27 $\pm$ 0.08 GB & 1.2 &  \\
 & Per-stay grid & 14.4 $\pm$ 0.2 GB & 11.4 $\pm$ 0.0 GB & 1.3 & 14.5 $\pm$ 0.3 GB & 9.57 $\pm$ 0.18 GB & 1.5 & 15.6 $\pm$ 0.4 GB \\
\addlinespace
MIMIC-IV 2.2 & Import & 43.6 $\pm$ 0.1 GB & 13.9 $\pm$ 0.1 GB & 3.1 & 43.2 $\pm$ 0.1 GB & 9.55 $\pm$ 0.02 GB & 4.5 &  \\
 & Load Heart Rate & 1.62 $\pm$ 0.05 GB & 2.28 $\pm$ 0.02 GB & 0.7 & 1.58 $\pm$ 0.04 GB & 1.62 $\pm$ 0.13 GB & 1.0 &  \\
 & Load 20 concepts & 9.26 $\pm$ 0.11 GB & 5.57 $\pm$ 0.33 GB & 1.7 & 9.36 $\pm$ 0.12 GB & 4.44 $\pm$ 0.00 GB & 2.1 & 6.09 $\pm$ 0.42 GB \\
 & Load SOFA & 8.66 $\pm$ 0.07 GB & 10.2 $\pm$ 0.1 GB & 0.8 & 8.45 $\pm$ 0.05 GB & 7.36 $\pm$ 0.07 GB & 1.1 &  \\
 & Per-stay grid & 12.9 $\pm$ 0.1 GB & 11.3 $\pm$ 0.1 GB & 1.1 & 13.2 $\pm$ 0.3 GB & 8.44 $\pm$ 0.05 GB & 1.6 & 11.9 $\pm$ 0.2 GB \\
\addlinespace
eICU & Import & 17.1 $\pm$ 0.2 GB & 7.45 $\pm$ 0.11 GB & 2.3 & 17.1 $\pm$ 0.2 GB & 5.47 $\pm$ 0.15 GB & 3.1 &  \\
 & Load Heart Rate & 15.4 $\pm$ 0.1 GB & 21.8 $\pm$ 0.2 GB & 0.7 & 15.3 $\pm$ 0.0 GB & 19.6 $\pm$ 0.8 GB & 0.8 &  \\
 & Load 20 concepts & 33.8 $\pm$ 0.1 GB & 30.4 $\pm$ 0.2 GB & 1.1 & 33.8 $\pm$ 0.0 GB & 23.4 $\pm$ 1.2 GB & 1.4 & 57.3 $\pm$ 2.0 GB \\
 & Load SOFA & 27.9 $\pm$ 0.3 GB & 34.4 $\pm$ 0.0 GB & 0.8 & 27.7 $\pm$ 0.1 GB & 27.6 $\pm$ 0.2 GB & 1.0 &  \\
 & Per-stay grid & 35.4 $\pm$ 0.1 GB & 36.3 $\pm$ 0.0 GB & 1.0 & 35.3 $\pm$ 0.1 GB & 29.5 $\pm$ 0.1 GB & 1.2 &  \\
\addlinespace
HiRID & Import & 22.4 $\pm$ 0.3 GB & 25.4 $\pm$ 0.1 GB & 0.9 & 17.5 $\pm$ 0.5 GB & 24.0 $\pm$ 0.9 GB & 0.7 &  \\
 & Load Heart Rate & 10.9 $\pm$ 0.0 GB & 7.16 $\pm$ 0.13 GB & 1.5 & 10.9 $\pm$ 0.0 GB & 7.91 $\pm$ 0.03 GB & 1.4 &  \\
 & Load 20 concepts & 17.3 $\pm$ 0.0 GB & 9.99 $\pm$ 0.04 GB & 1.7 & 17.3 $\pm$ 0.0 GB & 8.05 $\pm$ 0.13 GB & 2.2 & 24.6 $\pm$ 1.1 GB \\
 & Load SOFA & 13.1 $\pm$ 0.0 GB & 7.03 $\pm$ 0.06 GB & 1.9 & 13.1 $\pm$ 0.1 GB & 7.48 $\pm$ 0.43 GB & 1.7 &  \\
 & Per-stay grid & 17.6 $\pm$ 0.1 GB & 10.3 $\pm$ 0.2 GB & 1.7 & 17.5 $\pm$ 0.0 GB & 8.40 $\pm$ 0.36 GB & 2.1 & 21.4 $\pm$ 1.4 GB \\
\addlinespace
AUMCdb & Import & 87.6 $\pm$ 0.1 GB & 22.0 $\pm$ 0.2 GB & 4.0 & 87.4 $\pm$ 0.4 GB & 18.2 $\pm$ 0.5 GB & 4.8 &  \\
 & Load Heart Rate & 9.16 $\pm$ 0.00 GB & 7.89 $\pm$ 0.51 GB & 1.2 & 9.16 $\pm$ 0.00 GB & 7.97 $\pm$ 0.10 GB & 1.1 &  \\
 & Load 20 concepts & 13.7 $\pm$ 0.0 GB & 10.1 $\pm$ 0.6 GB & 1.4 & 13.7 $\pm$ 0.0 GB & 9.29 $\pm$ 0.09 GB & 1.5 & 25.3 $\pm$ 0.7 GB \\
 & Load SOFA & 10.6 $\pm$ 0.2 GB & 11.5 $\pm$ 0.2 GB & 0.9 & 11.2 $\pm$ 0.0 GB & 7.78 $\pm$ 0.05 GB & 1.4 &  \\
 & Per-stay grid & 14.8 $\pm$ 0.0 GB & 12.5 $\pm$ 0.3 GB & 1.2 & 14.7 $\pm$ 0.0 GB & 9.35 $\pm$ 0.12 GB & 1.6 & 23.6 $\pm$ 1.5 GB \\
\addlinespace
SICdb & Import & 16.3 $\pm$ 0.1 GB & 2.57 $\pm$ 0.02 GB & 6.3 & 16.1 $\pm$ 0.1 GB & 2.16 $\pm$ 0.03 GB & 7.5 &  \\
 & Load Heart Rate & 0.82 $\pm$ 0.02 GB & 0.87 $\pm$ 0.03 GB & 0.9 & 0.59 $\pm$ 0.00 GB & 0.52 $\pm$ 0.01 GB & 1.1 &  \\
 & Load 20 concepts & 4.57 $\pm$ 0.03 GB & 2.57 $\pm$ 0.18 GB & 1.8 & 3.89 $\pm$ 0.10 GB & 2.13 $\pm$ 0.00 GB & 1.8 & 2.81 $\pm$ 0.18 GB \\
 & Load SOFA & 7.42 $\pm$ 0.05 GB & 5.93 $\pm$ 0.03 GB & 1.3 & 6.98 $\pm$ 0.23 GB & 4.41 $\pm$ 0.02 GB & 1.6 &  \\
 & Per-stay grid & 8.55 $\pm$ 0.13 GB & 6.42 $\pm$ 0.03 GB & 1.3 & 7.96 $\pm$ 0.17 GB & 4.95 $\pm$ 0.01 GB & 1.6 & 6.70 $\pm$ 0.10 GB \\
\bottomrule
\end{tabular}
\par\smallskip\parbox{\linewidth}{\scriptsize Threads: \texttt{POLARS\_MAX\_THREADS} (pricu); data.table, fst and readr threads (ricu). pricu \texttt{n\_workers} = 1 except in the 4-workers column. ricu import is stock ricu (SICdb: patched, stock ricu cannot import it); ricu load and grid are patched (corrections applied in memory). Ratio: ricu / pricu mean. Empty: not part of the benchmark. Memory in GB ($10^9$ bytes).}
\end{table*}
\begin{table*}[p]
\centering\footnotesize
\caption{Linux server: wall time per stage, ricu vs pricu. OpenStack Foundation OpenStack Nova, AMD EPYC-Milan Processor, 1 TB, Ubuntu 24.04.5 LTS. Mean $\pm$ SD of $n = 3$ runs, one on each of three virtual machines of the same type.}
\label{tab:bench-linux-time}
\begin{tabular}{llllrllrl}
\toprule
 & & & & & & & & 8 threads, \\
 & & \multicolumn{3}{c}{8 threads} & \multicolumn{3}{c}{1 thread} & 4 workers \\
\cmidrule(lr){3-5}\cmidrule(lr){6-8}\cmidrule(l){9-9}
Dataset & Workload & ricu & pricu & ratio & ricu & pricu & ratio & pricu \\
\midrule
MIMIC-III & Import & 20.5 $\pm$ 0.5 min & 4.45 $\pm$ 0.14 min & 4.6 & 51.3 $\pm$ 1.0 min & 10.8 $\pm$ 0.4 min & 4.8 &  \\
 & Load Heart Rate & 13.5 $\pm$ 0.8 s & 3.88 $\pm$ 0.24 s & 3.5 & 15.6 $\pm$ 0.5 s & 8.93 $\pm$ 1.08 s & 1.7 &  \\
 & Load 20 concepts & 2.27 $\pm$ 0.09 min & 31.0 $\pm$ 2.6 s & 4.4 & 3.07 $\pm$ 0.11 min & 1.27 $\pm$ 0.10 min & 2.4 & 17.1 $\pm$ 1.6 s \\
 & Load SOFA & 5.47 $\pm$ 0.19 min & 1.01 $\pm$ 0.07 min & 5.4 & 6.38 $\pm$ 0.25 min & 2.13 $\pm$ 0.21 min & 3.0 &  \\
 & Per-stay grid & 7.78 $\pm$ 0.45 min & 1.56 $\pm$ 0.09 min & 5.0 & 9.31 $\pm$ 0.44 min & 3.58 $\pm$ 0.32 min & 2.6 & 48.9 $\pm$ 3.4 s \\
\addlinespace
MIMIC-IV 2.2 & Import & 33.7 $\pm$ 0.8 min & 6.85 $\pm$ 0.11 min & 4.9 & 1.56 $\pm$ 0.02 h & 15.4 $\pm$ 0.3 min & 6.1 &  \\
 & Load Heart Rate & 12.1 $\pm$ 0.8 s & 3.33 $\pm$ 0.15 s & 3.6 & 14.3 $\pm$ 1.1 s & 7.49 $\pm$ 0.65 s & 1.9 &  \\
 & Load 20 concepts & 2.03 $\pm$ 0.07 min & 32.8 $\pm$ 2.6 s & 3.7 & 2.67 $\pm$ 0.09 min & 1.33 $\pm$ 0.15 min & 2.0 & 17.3 $\pm$ 1.5 s \\
 & Load SOFA & 4.61 $\pm$ 0.31 min & 47.0 $\pm$ 3.7 s & 5.9 & 5.18 $\pm$ 0.25 min & 1.58 $\pm$ 0.17 min & 3.3 &  \\
 & Per-stay grid & 6.45 $\pm$ 0.32 min & 1.39 $\pm$ 0.09 min & 4.6 & 7.68 $\pm$ 0.39 min & 3.20 $\pm$ 0.32 min & 2.4 & 46.8 $\pm$ 2.2 s \\
\addlinespace
eICU & Import & 15.3 $\pm$ 0.2 min & 3.36 $\pm$ 0.04 min & 4.6 & 47.3 $\pm$ 0.7 min & 6.78 $\pm$ 0.13 min & 7.0 &  \\
 & Load Heart Rate & 58.3 $\pm$ 2.6 s & 22.4 $\pm$ 1.9 s & 2.6 & 1.52 $\pm$ 0.06 min & 58.3 $\pm$ 4.8 s & 1.6 &  \\
 & Load 20 concepts & 9.03 $\pm$ 0.32 min & 2.53 $\pm$ 0.03 min & 3.6 & 13.4 $\pm$ 0.6 min & 6.23 $\pm$ 0.17 min & 2.2 & 1.41 $\pm$ 0.08 min \\
 & Load SOFA & 14.3 $\pm$ 0.8 min & 2.05 $\pm$ 0.11 min & 7.0 & 16.4 $\pm$ 0.8 min & 5.00 $\pm$ 0.50 min & 3.3 &  \\
 & Per-stay grid & 22.9 $\pm$ 1.1 min & 4.78 $\pm$ 0.31 min & 4.8 & 28.9 $\pm$ 0.7 min & 12.3 $\pm$ 0.9 min & 2.3 &  \\
\addlinespace
HiRID & Import & 15.5 $\pm$ 0.1 min & 8.19 $\pm$ 0.13 min & 1.9 & 1.03 $\pm$ 0.03 h & 23.2 $\pm$ 0.5 min & 2.7 &  \\
 & Load Heart Rate & 54.8 $\pm$ 3.5 s & 13.1 $\pm$ 1.2 s & 4.2 & 1.16 $\pm$ 0.05 min & 25.0 $\pm$ 1.7 s & 2.8 &  \\
 & Load 20 concepts & 8.07 $\pm$ 0.34 min & 1.07 $\pm$ 0.07 min & 7.6 & 10.3 $\pm$ 0.4 min & 2.39 $\pm$ 0.15 min & 4.3 & 32.4 $\pm$ 3.9 s \\
 & Load SOFA & 5.77 $\pm$ 0.40 min & 38.9 $\pm$ 1.8 s & 8.9 & 6.96 $\pm$ 0.38 min & 1.13 $\pm$ 0.09 min & 6.2 &  \\
 & Per-stay grid & 13.5 $\pm$ 0.7 min & 1.80 $\pm$ 0.10 min & 7.5 & 16.9 $\pm$ 0.5 min & 3.87 $\pm$ 0.28 min & 4.4 & 52.9 $\pm$ 4.6 s \\
\addlinespace
AUMCdb & Import & 35.9 $\pm$ 1.1 min & 13.8 $\pm$ 0.5 min & 2.6 & 1.08 $\pm$ 0.04 h & 27.0 $\pm$ 0.9 min & 2.4 &  \\
 & Load Heart Rate & 42.3 $\pm$ 4.2 s & 8.38 $\pm$ 0.41 s & 5.0 & 49.7 $\pm$ 3.1 s & 16.4 $\pm$ 0.7 s & 3.0 &  \\
 & Load 20 concepts & 7.19 $\pm$ 0.31 min & 52.3 $\pm$ 6.7 s & 8.2 & 9.39 $\pm$ 0.17 min & 1.87 $\pm$ 0.06 min & 5.0 & 26.9 $\pm$ 2.9 s \\
 & Load SOFA & 4.50 $\pm$ 0.24 min & 41.9 $\pm$ 4.4 s & 6.4 & 5.29 $\pm$ 0.31 min & 1.37 $\pm$ 0.18 min & 3.9 &  \\
 & Per-stay grid & 12.3 $\pm$ 0.5 min & 1.55 $\pm$ 0.13 min & 8.0 & 14.5 $\pm$ 0.7 min & 3.29 $\pm$ 0.22 min & 4.4 & 44.6 $\pm$ 3.0 s \\
\addlinespace
SICdb & Import & 2.94 $\pm$ 0.06 min & 26.4 $\pm$ 2.3 s & 6.7 & 8.19 $\pm$ 0.01 min & 38.0 $\pm$ 1.9 s & 12.9 &  \\
 & Load Heart Rate & 3.22 $\pm$ 0.38 s & 1.43 $\pm$ 0.04 s & 2.2 & 3.46 $\pm$ 0.30 s & 2.45 $\pm$ 0.19 s & 1.4 &  \\
 & Load 20 concepts & 34.5 $\pm$ 2.4 s & 10.9 $\pm$ 0.2 s & 3.2 & 48.8 $\pm$ 2.1 s & 23.5 $\pm$ 1.2 s & 2.1 & 6.16 $\pm$ 0.42 s \\
 & Load SOFA & 1.56 $\pm$ 0.12 min & 25.5 $\pm$ 1.7 s & 3.7 & 1.79 $\pm$ 0.10 min & 39.3 $\pm$ 2.2 s & 2.7 &  \\
 & Per-stay grid & 2.07 $\pm$ 0.14 min & 36.9 $\pm$ 0.7 s & 3.4 & 2.52 $\pm$ 0.11 min & 1.12 $\pm$ 0.05 min & 2.3 & 24.3 $\pm$ 1.5 s \\
\bottomrule
\end{tabular}
\par\smallskip\parbox{\linewidth}{\scriptsize Threads: \texttt{POLARS\_MAX\_THREADS} (pricu); data.table, fst and readr threads (ricu). pricu \texttt{n\_workers} = 1 except in the 4-workers column. ricu import is stock ricu (SICdb: patched, stock ricu cannot import it); ricu load and grid are patched (corrections applied in memory). Ratio: ricu / pricu mean. Empty: not part of the benchmark.}
\end{table*}
\begin{table*}[p]
\centering\footnotesize
\caption{Linux server: peak memory (resident set size) per stage, ricu vs pricu. OpenStack Foundation OpenStack Nova, AMD EPYC-Milan Processor, 1 TB, Ubuntu 24.04.5 LTS. Mean $\pm$ SD of $n = 3$ runs, one on each of three virtual machines of the same type.}
\label{tab:bench-linux-memory}
\begin{tabular}{llllrllrl}
\toprule
 & & & & & & & & 8 threads, \\
 & & \multicolumn{3}{c}{8 threads} & \multicolumn{3}{c}{1 thread} & 4 workers \\
\cmidrule(lr){3-5}\cmidrule(lr){6-8}\cmidrule(l){9-9}
Dataset & Workload & ricu & pricu & ratio & ricu & pricu & ratio & pricu \\
\midrule
MIMIC-III & Import & 37.4 $\pm$ 0.0 GB & 8.38 $\pm$ 0.03 GB & 4.5 & 37.4 $\pm$ 0.0 GB & 6.09 $\pm$ 0.01 GB & 6.1 &  \\
 & Load Heart Rate & 1.28 $\pm$ 0.00 GB & 2.24 $\pm$ 0.09 GB & 0.6 & 1.28 $\pm$ 0.00 GB & 1.63 $\pm$ 0.01 GB & 0.8 &  \\
 & Load 20 concepts & 5.27 $\pm$ 0.06 GB & 4.03 $\pm$ 0.10 GB & 1.3 & 5.22 $\pm$ 0.02 GB & 3.95 $\pm$ 0.00 GB & 1.3 & 5.29 $\pm$ 0.09 GB \\
 & Load SOFA & 6.08 $\pm$ 0.02 GB & 10.1 $\pm$ 0.2 GB & 0.6 & 6.06 $\pm$ 0.01 GB & 7.99 $\pm$ 0.09 GB & 0.8 &  \\
 & Per-stay grid & 8.34 $\pm$ 0.08 GB & 11.0 $\pm$ 0.1 GB & 0.8 & 8.32 $\pm$ 0.15 GB & 8.91 $\pm$ 0.02 GB & 0.9 & 15.0 $\pm$ 0.2 GB \\
\addlinespace
MIMIC-IV 2.2 & Import & 42.4 $\pm$ 0.4 GB & 12.8 $\pm$ 0.1 GB & 3.3 & 42.2 $\pm$ 0.5 GB & 10.5 $\pm$ 0.2 GB & 4.0 &  \\
 & Load Heart Rate & 1.01 $\pm$ 0.00 GB & 2.00 $\pm$ 0.14 GB & 0.5 & 1.01 $\pm$ 0.00 GB & 1.36 $\pm$ 0.06 GB & 0.7 &  \\
 & Load 20 concepts & 5.09 $\pm$ 0.04 GB & 4.34 $\pm$ 0.16 GB & 1.2 & 5.03 $\pm$ 0.03 GB & 4.32 $\pm$ 0.00 GB & 1.2 & 5.04 $\pm$ 0.23 GB \\
 & Load SOFA & 5.72 $\pm$ 0.03 GB & 10.2 $\pm$ 0.7 GB & 0.6 & 5.41 $\pm$ 0.02 GB & 7.11 $\pm$ 0.02 GB & 0.8 &  \\
 & Per-stay grid & 8.04 $\pm$ 0.17 GB & 11.5 $\pm$ 0.2 GB & 0.7 & 7.76 $\pm$ 0.12 GB & 8.19 $\pm$ 0.05 GB & 0.9 & 11.7 $\pm$ 0.7 GB \\
\addlinespace
eICU & Import & 13.9 $\pm$ 0.0 GB & 7.10 $\pm$ 0.16 GB & 2.0 & 13.6 $\pm$ 0.0 GB & 5.18 $\pm$ 0.02 GB & 2.6 &  \\
 & Load Heart Rate & 15.3 $\pm$ 0.0 GB & 20.0 $\pm$ 0.1 GB & 0.8 & 15.3 $\pm$ 0.0 GB & 15.9 $\pm$ 0.0 GB & 1.0 &  \\
 & Load 20 concepts & 19.8 $\pm$ 0.0 GB & 23.8 $\pm$ 0.1 GB & 0.8 & 19.8 $\pm$ 0.1 GB & 18.4 $\pm$ 0.0 GB & 1.1 & 53.8 $\pm$ 3.4 GB \\
 & Load SOFA & 22.0 $\pm$ 0.0 GB & 34.2 $\pm$ 0.8 GB & 0.6 & 22.0 $\pm$ 0.0 GB & 27.4 $\pm$ 0.0 GB & 0.8 &  \\
 & Per-stay grid & 25.3 $\pm$ 0.7 GB & 35.5 $\pm$ 0.2 GB & 0.7 & 25.6 $\pm$ 0.1 GB & 29.1 $\pm$ 0.0 GB & 0.9 &  \\
\addlinespace
HiRID & Import & 9.62 $\pm$ 0.23 GB & 12.8 $\pm$ 0.1 GB & 0.8 & 9.11 $\pm$ 0.26 GB & 10.5 $\pm$ 0.1 GB & 0.9 &  \\
 & Load Heart Rate & 7.03 $\pm$ 0.00 GB & 7.38 $\pm$ 0.35 GB & 1.0 & 7.02 $\pm$ 0.00 GB & 7.32 $\pm$ 0.36 GB & 1.0 &  \\
 & Load 20 concepts & 7.72 $\pm$ 0.00 GB & 8.91 $\pm$ 0.07 GB & 0.9 & 7.71 $\pm$ 0.00 GB & 7.25 $\pm$ 0.19 GB & 1.1 & 24.7 $\pm$ 1.5 GB \\
 & Load SOFA & 6.28 $\pm$ 0.00 GB & 6.57 $\pm$ 0.06 GB & 1.0 & 6.24 $\pm$ 0.02 GB & 6.55 $\pm$ 0.04 GB & 1.0 &  \\
 & Per-stay grid & 7.76 $\pm$ 0.00 GB & 9.01 $\pm$ 0.11 GB & 0.9 & 7.76 $\pm$ 0.00 GB & 7.25 $\pm$ 0.23 GB & 1.1 & 22.7 $\pm$ 0.7 GB \\
\addlinespace
AUMCdb & Import & 82.2 $\pm$ 0.0 GB & 19.5 $\pm$ 0.1 GB & 4.2 & 82.2 $\pm$ 0.0 GB & 16.0 $\pm$ 0.0 GB & 5.1 &  \\
 & Load Heart Rate & 3.76 $\pm$ 0.00 GB & 7.23 $\pm$ 0.26 GB & 0.5 & 3.75 $\pm$ 0.00 GB & 6.41 $\pm$ 0.05 GB & 0.6 &  \\
 & Load 20 concepts & 6.22 $\pm$ 0.00 GB & 7.90 $\pm$ 0.25 GB & 0.8 & 5.93 $\pm$ 0.00 GB & 7.12 $\pm$ 0.04 GB & 0.8 & 23.0 $\pm$ 0.9 GB \\
 & Load SOFA & 5.24 $\pm$ 0.05 GB & 10.7 $\pm$ 0.3 GB & 0.5 & 5.45 $\pm$ 0.07 GB & 7.44 $\pm$ 0.01 GB & 0.7 &  \\
 & Per-stay grid & 5.82 $\pm$ 0.07 GB & 11.0 $\pm$ 0.3 GB & 0.5 & 5.76 $\pm$ 0.00 GB & 7.97 $\pm$ 0.01 GB & 0.7 & 21.8 $\pm$ 1.5 GB \\
\addlinespace
SICdb & Import & 15.2 $\pm$ 0.0 GB & 2.35 $\pm$ 0.02 GB & 6.4 & 15.2 $\pm$ 0.0 GB & 1.87 $\pm$ 0.03 GB & 8.1 &  \\
 & Load Heart Rate & 0.32 $\pm$ 0.00 GB & 0.87 $\pm$ 0.02 GB & 0.4 & 0.32 $\pm$ 0.00 GB & 0.53 $\pm$ 0.01 GB & 0.6 &  \\
 & Load 20 concepts & 2.17 $\pm$ 0.03 GB & 2.02 $\pm$ 0.10 GB & 1.1 & 2.16 $\pm$ 0.03 GB & 1.99 $\pm$ 0.02 GB & 1.1 & 1.98 $\pm$ 0.02 GB \\
 & Load SOFA & 3.81 $\pm$ 0.03 GB & 6.08 $\pm$ 0.03 GB & 0.6 & 3.81 $\pm$ 0.05 GB & 4.52 $\pm$ 0.00 GB & 0.8 &  \\
 & Per-stay grid & 4.32 $\pm$ 0.10 GB & 6.87 $\pm$ 0.18 GB & 0.6 & 4.35 $\pm$ 0.07 GB & 4.90 $\pm$ 0.15 GB & 0.9 & 6.76 $\pm$ 0.15 GB \\
\bottomrule
\end{tabular}
\par\smallskip\parbox{\linewidth}{\scriptsize Threads: \texttt{POLARS\_MAX\_THREADS} (pricu); data.table, fst and readr threads (ricu). pricu \texttt{n\_workers} = 1 except in the 4-workers column. ricu import is stock ricu (SICdb: patched, stock ricu cannot import it); ricu load and grid are patched (corrections applied in memory). Ratio: ricu / pricu mean. Empty: not part of the benchmark. Memory in GB ($10^9$ bytes).}
\end{table*}
 
\section{Example session}\label{sec:session}
Figure~\ref{fig:session} shows a complete session on the openly available MIMIC-III demo dataset.
The same calls work for every supported source that provides the requested concepts.
\begin{figure*}[!t]
\begin{lstlisting}[basicstyle=\ttfamily\scriptsize, columns=fullflexible, keepspaces=true, frame=single, xleftmargin=2mm, xrightmargin=2mm, aboveskip=1mm, belowskip=0mm]
import pricu
from datetime import timedelta

pricu.download_src("mimic_demo")          # open demo data; credentialed sources ask for a PhysioNet login
pricu.import_src("mimic_demo")            # CSV -> Parquet, done once
src = pricu.attach_src("mimic_demo")

tbl = pricu.load_concepts(["hr", "lact", "sofa"], src, interval=timedelta(hours=1))   # one wide TsTable
dyn, sta = pricu.extract_ts(["hr", "map", "lact", "sofa"], src, static=["age", "sex"],
                            max_len=timedelta(days=7))                                # per-stay hourly grid
pricu.export_meds(["hr", "map", "lact"], src, "meds_out")                             # optional event export
\end{lstlisting}
\caption{Example session on the openly available MIMIC-III demo dataset: download and import, loading of concepts, extraction of hourly per-stay grids and export of events in the MEDS format.}
\label{fig:session}
\end{figure*}
Two example notebooks on the demo datasets (one source in detail and one concept across the three demos) are part of the documentation.

\begin{figure*}[!tp]
\centering
\includegraphics[width=\textwidth]{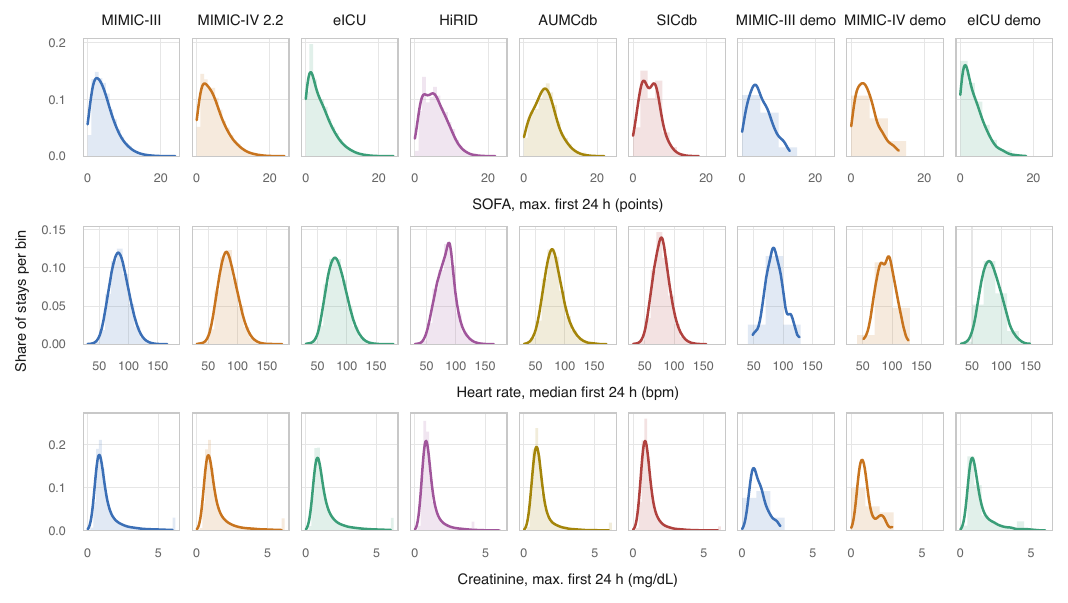}
\caption{The three distributions of Figure~1B with the same definitions, one panel per database.
In SICdb, the SOFA score has no neurological points and at most two respiratory points (Section~\ref{sec:diff}).}
\label{fig:dist-source}
\end{figure*}

\begin{figure*}[!tp]
\centering
\includegraphics[width=\textwidth]{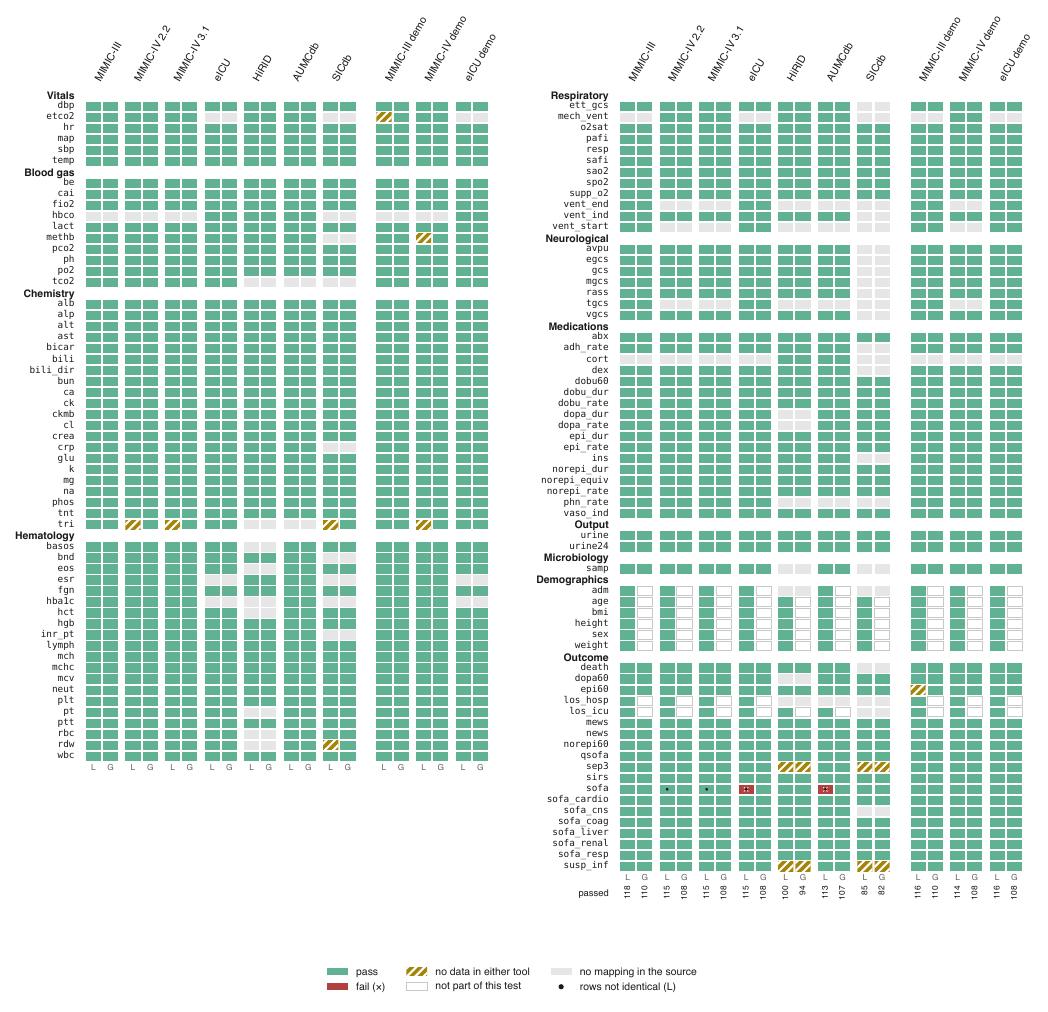}
\caption{Outcome of the comparison with \texttt{ricu} for every concept and source.
L is the concept test and G the per-stay test on the hourly grid (Section~\ref{sec:protocol}).
The last line gives the number of passed pairs per column.
They add up to 1,107 for L and 1,043 for G.
A dot marks the four pairs whose rows are not identical.
The two failed pairs are the SOFA score in eICU and AUMCdb (Section~\ref{sec:results}).
For \texttt{hr}, \texttt{map} and \texttt{sofa}, G also covers the 30-minute grid.
The tests of the stay windows and of the two multi-concept tables are not shown and passed in every source.
MIMIC-IV records troponin~T, and the troponin~I item used by \texttt{tri} has no measurements.
The methaemoglobin results of the MIMIC-IV demo carry no hospital admission and so belong to no ICU stay.
The MIMIC-III demo has no end-tidal CO$_2$ values and no epinephrine infusion of 60~minutes or longer.
HiRID and SICdb have no microbiology sample data, so suspected infection is not derived.
There, \texttt{ricu} stops with an error, and \texttt{pricu} returns an empty table with a warning.}
\label{fig:parity}
\end{figure*}

\begin{figure*}[!tp]
\centering
\includegraphics[width=\textwidth]{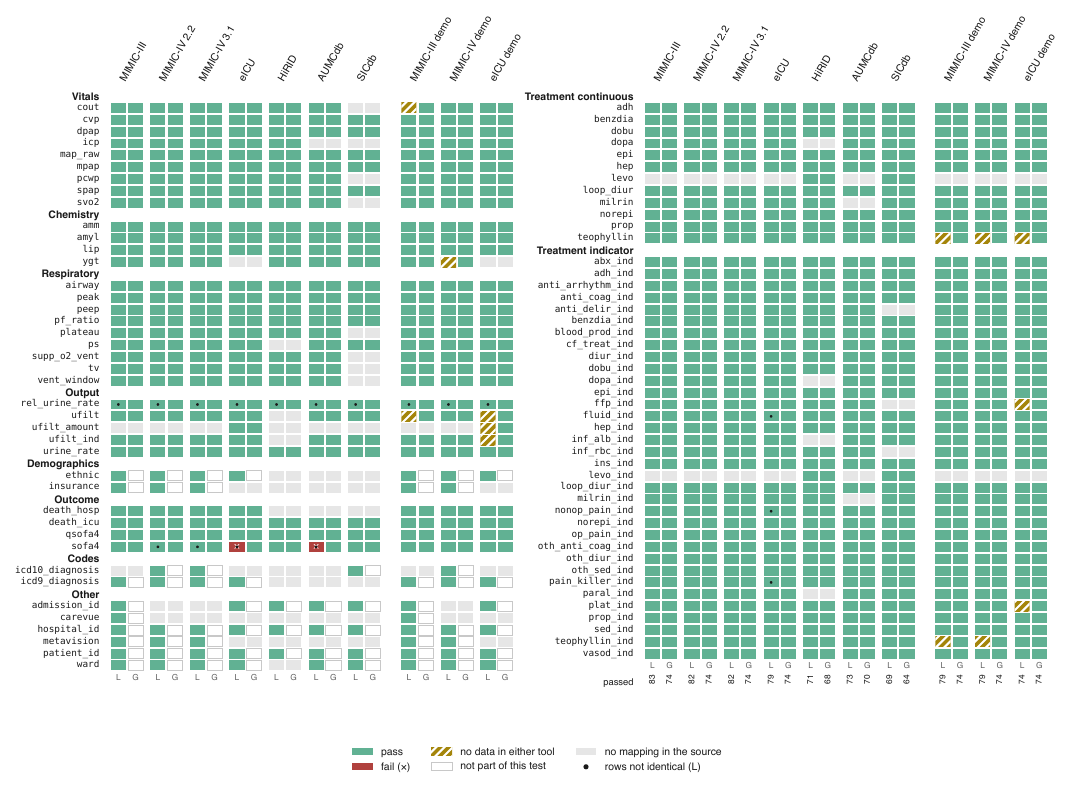}
\caption{Outcome of the comparison with \texttt{ricu} for every added concept and source, against \texttt{ricu} with their R definitions added.
L is the concept test and G the per-stay test on the hourly grid.
The last line gives the number of passed pairs per column.
They add up to 771 for L and 720 for G.
A dot marks the 17 pairs whose rows are not identical.
The two failed pairs are \texttt{sofa4} in eICU and AUMCdb (Section~\ref{sec:results-added}).}
\label{fig:parity-added}
\end{figure*}

\section{Use of artificial intelligence tools}\label{sec:ai}
\textbf{Text.} Large language models (Claude Opus 5.5 and Fable 5.2, Anthropic; GPT-6.2 Sol and GPT-6.2 Astra, OpenAI) were used to help phrase or rephrase parts of the manuscript and the Supplementary Material; the authors reviewed and edited all text.

\textbf{Code.} Large parts of the source code of \texttt{pricu}, of its tests and of the comparison harness were written with coding agents based on large language models.
We used Claude Code (Anthropic) with Claude Opus 5.5 and Fable 5.2, and Codex (OpenAI) with GPT-6.2 Sol and GPT-6.2 Astra, the same models as for the text.
The agents further reviewed code changes and investigated disagreements with \texttt{ricu}.
All changes were reviewed before merging by a separate agent that had not written the change and by a human author, and the behavior of the resulting code was checked by the comparison with \texttt{ricu} described in the main text.

The authors take full responsibility for the software and for the content of the article.


\begin{thebibliography}{10}

\bibitem{bennett2023ricu}
N.~Bennett et~al.
\newblock {ricu}: {R}'s interface to intensive care data.
\newblock {\em GigaScience}, 12:giad041, 2023.

\bibitem{bone1992sirs}
R.~C. Bone et~al.
\newblock Definitions for sepsis and organ failure and guidelines for the use
  of innovative therapies in sepsis.
\newblock {\em Chest}, 101:1644--1655, 1992.

\bibitem{bradwell2022harmonizing}
K.~R. Bradwell et~al.
\newblock Harmonizing units and values of quantitative data elements in a very
  large nationally pooled electronic health record ({EHR}) dataset.
\newblock {\em J Am Med Inform Assoc}, 29:1172--1182, 2022.

\bibitem{brauckmann2026weavehr}
P.~Brauckmann et~al.
\newblock {WeavEHR}.
\newblock \url{https://github.com/aidh-ms/WeavEHR}, 2026.
\newblock Version 0.3.0.

\bibitem{Burger2025.07.25.25331635}
M.~Burger et~al.
\newblock A foundation model for intensive care: unlocking generalization
  across tasks and domains at scale.
\newblock {\em medRxiv}, 2026.
\newblock doi:10.1101/2025.07.25.25331635.

\bibitem{burger2024foundationmodelscriticalcare}
M.~Burger et~al.
\newblock Towards foundation models for critical care time series.
\newblock arXiv:2411.16346, 2024.

\bibitem{DANS-amsterdamumcdb-rembrandt}
[dataset] P.~W.~G. Elbers.
\newblock {AmsterdamUMCdb} (version 1.0.2, {Rembrandt}).
\newblock DANS Data Station Life Sciences, 2019.
\newblock doi:10.17026/dans-22u-f8vd.

\bibitem{hirid}
[dataset] M.~Faltys et~al.
\newblock {HiRID}, a high time-resolution {ICU} dataset (version 1.1.1).
\newblock PhysioNet, 2021.
\newblock doi:10.13026/nkwc-js72.

\bibitem{goldberger2000physiobank}
A.~L. Goldberger et~al.
\newblock {PhysioBank}, {PhysioToolkit}, and {PhysioNet}: components of a new
  research resource for complex physiologic signals.
\newblock {\em Circulation}, 101:e215--e220, 2000.

\bibitem{hripcsak2015ohdsi}
G.~Hripcsak et~al.
\newblock {Observational Health Data Sciences and Informatics (OHDSI)}:
  opportunities for observational researchers.
\newblock {\em Stud Health Technol Inform}, 216:574--578, 2015.

\bibitem{huser2025rms}
M.~H{\"u}ser et~al.
\newblock {RMS}: a {ML}-based system for {ICU} respiratory monitoring and
  resource planning.
\newblock {\em npj Digit Med}, 8:775, 2025.

\bibitem{hyland2020early}
S.~L. Hyland et~al.
\newblock Early prediction of circulatory failure in the intensive care unit
  using machine learning.
\newblock {\em Nat Med}, 26:364--373, 2020.

\bibitem{johnson_mimic-iv-ed_2023}
[dataset] A.~Johnson et~al.
\newblock {MIMIC-IV-ED} (version 2.2).
\newblock PhysioNet, 2023.
\newblock doi:10.13026/5ntk-km72.

\bibitem{PhysioNet-mimiciv-3.1}
[dataset] A.~Johnson et~al.
\newblock {MIMIC-IV} (version 3.1).
\newblock PhysioNet, 2024.
\newblock doi:10.13026/kpb9-mt58.

\bibitem{PhysioNet-mimic-iv-demo-2.2}
[dataset] A.~Johnson et~al.
\newblock {MIMIC-IV Clinical Database Demo} (version 2.2).
\newblock PhysioNet, 2023.
\newblock doi:10.13026/dp1f-ex47.

\bibitem{PhysioNet-mimiciv-2.2}
[dataset] A.~Johnson et~al.
\newblock {MIMIC-IV} (version 2.2).
\newblock PhysioNet, 2023.
\newblock doi:10.13026/6mm1-ek67.

\bibitem{PhysioNet-eicu-crd-demo-2.0.1}
[dataset] A.~Johnson et~al.
\newblock {eICU Collaborative Research Database Demo} (version 2.0.1).
\newblock PhysioNet, 2021.
\newblock doi:10.13026/4mxk-na84.

\bibitem{PhysioNet-mimiciii-demo-1.4}
[dataset] A.~Johnson et~al.
\newblock {MIMIC-III Clinical Database Demo} (version 1.4).
\newblock PhysioNet, 2019.
\newblock doi:10.13026/C2HM2Q.

\bibitem{MIMIC-III}
[dataset] A.~Johnson et~al.
\newblock {MIMIC-III Clinical Database} (version 1.4).
\newblock PhysioNet, 2016.
\newblock doi:10.13026/C2XW26.

\bibitem{johnson2023mimic}
A.~E.~W. Johnson et~al.
\newblock {MIMIC-IV}, a freely accessible electronic health record dataset.
\newblock {\em Sci Data}, 10:1, 2023.

\bibitem{johnson2016mimic}
A.~E.~W. Johnson et~al.
\newblock {MIMIC-III}, a freely accessible critical care database.
\newblock {\em Sci Data}, 3:160035, 2016.

\bibitem{johnson2018mimiccode}
A.~E.~W. Johnson et~al.
\newblock The {MIMIC Code Repository}: enabling reproducibility in critical
  care research.
\newblock {\em J Am Med Inform Assoc}, 25:32--39, 2018.

\bibitem{kansal2025mcmed}
[dataset] A.~Kansal et~al.
\newblock Multimodal clinical monitoring in the emergency department ({MC-MED})
  (version 1.0.1).
\newblock PhysioNet, 2025.
\newblock doi:10.13026/wvyw-g663.

\bibitem{pmlr-v225-kuznetsova23a-step-embedding}
R.~Kuznetsova et~al.
\newblock On the importance of step-wise embeddings for heterogeneous clinical
  time-series.
\newblock {\em Proc ML4H, PMLR 225}, 268--291, 2023.

\bibitem{PhysioNet-picdb-1.1.0}
[dataset] H.~Li et~al.
\newblock {Paediatric Intensive Care} database (version 1.1.0).
\newblock PhysioNet, 2020.
\newblock doi:10.13026/32x9-wv38.

\bibitem{lim2024inspire}
[dataset] L.~Lim and H.~Lee.
\newblock {INSPIRE}, a publicly available research dataset for perioperative
  medicine (version 1.3).
\newblock PhysioNet, 2024.
\newblock doi:10.13026/46m4-f655.

\bibitem{10.1093/rssdat/udag001}
M.~Londschien et~al.
\newblock Domain generalization and adaptation in intensive care with anchor
  regression.
\newblock {\em {RSS} Data Sci Artif Intell}, 2:udag001, 2026.

\bibitem{mcdermott2025meds}
M.~B.~A. McDermott et~al.
\newblock {MEDS}: building models and tools in a reproducible health {AI}
  ecosystem.
\newblock {\em Proc ACM SIGKDD}, 6243--6244, 2025.

\bibitem{mcdonald2003loinc}
C.~J. McDonald et~al.
\newblock {LOINC}, a universal standard for identifying laboratory
  observations: a 5-year update.
\newblock {\em Clin Chem}, 49:624--633, 2003.

\bibitem{moor2023predicting}
M.~Moor et~al.
\newblock Predicting sepsis using deep learning across international sites: a
  retrospective development and validation study.
\newblock {\em EClinicalMedicine}, 62:102124, 2023.

\bibitem{nwicu-dataset}
[dataset] D.~Moukheiber et~al.
\newblock {Northwestern ICU (NWICU)} database (version 0.1.0).
\newblock PhysioNet, 2024.
\newblock doi:10.13026/s84w-1829.

\bibitem{olliver2023blendedicu}
M.~Oliver et~al.
\newblock Introducing the {BlendedICU} dataset, the first harmonized,
  international intensive care dataset.
\newblock {\em J Biomed Inform}, 146:104502, 2023.

\bibitem{PhysioNet-eicu-crd-2.0}
[dataset] T.~Pollard et~al.
\newblock {eICU Collaborative Research Database} (version 2.0).
\newblock PhysioNet, 2019.
\newblock doi:10.13026/C2WM1R.

\bibitem{pollard2018eicu}
T.~J. Pollard et~al.
\newblock The {eICU Collaborative Research Database}, a freely available
  multi-center database for critical care research.
\newblock {\em Sci Data}, 5:180178, 2018.

\bibitem{rockenschaub2024impact}
P.~Rockenschaub et~al.
\newblock The impact of multi-institution datasets on the generalizability of
  machine learning prediction models in the {ICU}.
\newblock {\em Crit Care Med}, 52:1710--1721, 2024.

\bibitem{PhysioNet-sicdb-1.0.6}
[dataset] N.~Rodemund et~al.
\newblock {Salzburg Intensive Care database (SICdb)} (version 1.0.6).
\newblock PhysioNet, 2023.
\newblock doi:10.13026/dm9f-dm56.

\bibitem{rodemund2023sicdb}
N.~Rodemund et~al.
\newblock The {Salzburg Intensive Care} database ({SICdb}): an openly available
  critical care dataset.
\newblock {\em Intensive Care Med}, 49:700--702, 2023.

\bibitem{sepsis-3-consensus}
M.~Singer et~al.
\newblock The third international consensus definitions for sepsis and septic
  shock ({Sepsis-3}).
\newblock {\em JAMA}, 315:801--810, 2016.

\bibitem{subbe2001mews}
C.~P. Subbe et~al.
\newblock Validation of a modified {Early Warning Score} in medical admissions.
\newblock {\em QJM}, 94:521--526, 2001.

\bibitem{amsterdam-umcdb}
P.~J. Thoral et~al.
\newblock Sharing {ICU} patient data responsibly under the {Society of Critical
  Care Medicine/European Society of Intensive Care Medicine} joint data science
  collaboration: the {Amsterdam University Medical Centers Database
  (AmsterdamUMCdb)} example.
\newblock {\em Crit Care Med}, 49:e563--e577, 2021.

\bibitem{van2023yet}
R.~van~de Water et~al.
\newblock Yet another {ICU} benchmark: a flexible multi-center framework for
  clinical {ML}.
\newblock {\em Proc ICLR}, 2024.

\bibitem{vincent1996sofa}
J.~L. Vincent et~al.
\newblock The {SOFA} ({Sepsis-related Organ Failure Assessment}) score to
  describe organ dysfunction/failure.
\newblock {\em Intensive Care Med}, 22:707--710, 1996.

\bibitem{polars}
R.~Vink et~al.
\newblock Polars.
\newblock Zenodo, 2026.
\newblock Version 2.1.0. doi:10.5281/zenodo.7697217.

\bibitem{williams2022news}
B.~Williams.
\newblock The {National Early Warning Score}: from concept to {NHS}
  implementation.
\newblock {\em Clin Med}, 22:499--505, 2022.

\bibitem{wornow2023ehrshot}
M.~Wornow et~al.
\newblock {EHRSHOT}: an {EHR} benchmark for few-shot evaluation of foundation
  models.
\newblock {\em Adv Neural Inf Process Syst 36}, 67125--67137, 2023.

\bibitem{wu2026pyhealth20comprehensiveopensource}
J.~Wu et~al.
\newblock {PyHealth} 2.0: a comprehensive open-source toolkit for accessible
  and reproducible clinical deep learning.
\newblock {\em Proc ICML, PMLR 306}, 135821--135859, 2026.

\bibitem{zigong-ehr-dataset}
[dataset] P.~Xu et~al.
\newblock Critical care database comprising patients with infection at {Zigong
  Fourth People's Hospital} (version 1.1).
\newblock PhysioNet, 2022.
\newblock doi:10.13026/xpt9-z726.

\bibitem{yang2023pyhealth}
C.~Yang et~al.
\newblock {PyHealth}: a deep learning toolkit for healthcare applications.
\newblock {\em Proc ACM SIGKDD}, 5788--5789, 2023.

\bibitem{yeche2024dynamicsurvivalanalysisearly}
H.~Y{\`e}che et~al.
\newblock Dynamic survival analysis for early event prediction.
\newblock {\em Proc CHIL, PMLR 248}, 540--557, 2024.

\end{thebibliography}
\end{document}